\documentclass[aps,prb,reprint,superscriptaddress,longbibliography,floatfix]{revtex4-2}
\usepackage{amsmath,amssymb,graphicx,bm,booktabs}
\usepackage{xcolor}
\usepackage{microtype}
\AtBeginDocument{\microtypesetup{activate=false}}
\usepackage[pass]{geometry}
\usepackage[hidelinks]{hyperref}
\newcommand{\Li}{\operatorname{Li}}
\newcommand{\dd}{\mathrm d}
\newcommand{\reg}{\mathrm{reg}}
\newcommand{\qp}{\mathrm{qp}}
\newcommand{\eq}{\mathrm{eq}}
\newcommand{\fr}{\mathrm{fr}}
\makeatletter
\newcommand{\bstctlcite}[1]{\@bsphack\if@filesw\immediate\write\@auxout{\string\citation{#1}}\fi\@esphack}
\makeatother
\begin{document}

\title{Supercurrent limits and Majorana localization near a Lifshitz point}

\author{Tigran A.~Sedrakyan}
\affiliation{Department of Physics, University of Massachusetts, Amherst, Massachusetts 01003, USA}
\affiliation{A.~Alikhanyan National Science Laboratory, Br.~Alikhanian 2, Yerevan 0036, Armenia}
\author{Ke Wang}
\affiliation{Department of Physics and Astronomy, University of Rochester, Rochester, New York, USA} 
\affiliation{Department of Physics and James Franck Institute, University of Chicago, Chicago, Illinois, USA} 
\affiliation{Leinweber Institute for Theoretical Physics, University of Chicago, Chicago, Illinois, USA}

\begin{abstract}
Optimizing supercurrent in a topological superconducting wire changes how well its Majorana end states remain spatially isolated. For a current-carrying Kitaev chain with fixed pairing amplitude and chemical potential, we determine the low-temperature crossover of the maximum current and connect it quantitatively to the end states. The smooth background current slope selects a $T\ln(T_*/T)$ reduction, a marginal $T^2\ln^2(T_*/T)$ law, or exponentially small suppression when the maximum retains a finite gap. We determine the scales $T_*$ and the optimal phase gradients. At the quadratic gap closing, the equilibrium stiffness acquires a negative contribution proportional to $-T^{-1/2}$. We show that with the long-wire limit taken before $T\to0$, this equilibrium current-response anomaly grows in magnitude even though the thermal quasiparticle density vanishes as $\sqrt T$. Our exact lattice solution gives a diverging Majorana localization length at a generic finite-momentum closing, resolving the apparent vanishing penetration length obtained by extrapolating an earlier first-order continuum approximation. We show that retaining the quadratic normal-state dispersion restores the divergent localization length. Combining the current optimum with the end-state solution determines the localization length and end-site weight, together with the leading finite-length splitting near the gap closing for well-separated ends. Following the current maximum on cooling can therefore increase the current while weakening spatial isolation. Our semiconductor nanowire calculation identifies an illustrative finite-temperature window with separated end states and weak bulk excitation, together with the length and relaxation requirements for complementary end-state and slow phase-response measurements.
\end{abstract}
\maketitle

\section{Introduction}
\label{sec:introduction}

Supercurrent offers a direct way to control the quantum states at the ends of a topological superconducting wire. Such a wire can host a Majorana state at each end. Together they form a fermionic level that can be empty or occupied. Keeping their wavefunctions far apart suppresses their mutual coupling, while a gap in the excitation spectrum separates them from states inside the wire~\cite{Kitaev2001,Alicea2012}. Semiconductor wires provide a route to this setting by combining pairing induced by a nearby superconductor, a coupling between spin and motion, and a magnetic field~\cite{Sau2010,Lutchyn2010,Oreg2010,Stanescu2011}. The superconducting phase then becomes a useful control: a steady change of phase along the wire drives a supercurrent and shifts its excitation energies~\cite{Lutchyn2018,Prada2020,Flensberg2021}.

Phase control offers a route from creating Majorana end states to manipulating the information they share. Supercurrents can tune their coupling and reshape the gap that separates them from bulk excitations~\cite{Romito2012,Takasan2022,Maiellaro2023,Maiellaro2026}. In planar Josephson junctions, a controlled phase difference provides another route to a state with localized Majorana end states~\cite{Hell2017,Pientka2017}. Magnetic-flux control and superconducting islands then provide proposed ways to couple, exchange, and read out these states~\cite{vanHeck2012,Hyart2013,Aasen2016,Karzig2017,Plugge2017}. Experiments have brought this connection between phase and spectrum within reach: planar junctions show phase-dependent conductance features consistent with topological superconductivity~\cite{Fornieri2019,Ren2019}, and measured asymmetries in the excitation spectrum have been interpreted in terms of finite Cooper-pair momentum~\cite{Banerjee2023}. The next question is how to use such control while keeping the end states isolated. Measurements of the bulk gap, length-dependent end-state energies, and fermion parity---whether the electron number is even or odd---offer complementary probes~\cite{Chang2015,Albrecht2016,Aghaee2023,Aghaee2025}. For a wire carrying a uniform supercurrent, connecting these probes requires a quantitative link between the current, the excitation gap, and the spatial extent of the end states. This motivates our question: \emph{how much current can a wire carry while its Majorana end states remain well separated, and how can a measurement identify the limiting process?}

The central result is a quantitative link between the optimized-current crossover and Majorana localization. We use the current-carrying Kitaev chain, whose spectrum, zero-temperature current, and bulk correlations are established~\cite{Medina2024,MedinaCorr2024,MedinaDensity2025}. The background current slope separates a maximum that retains a finite gap from two that approach the closing. We derive their activated, $T\ln(T_*/T)$, and marginal $T^2\ln^2(T_*/T)$ current-loss laws and a near-closing balance equation connecting the regimes. This extends the known zero-temperature current~\cite{Medina2024} to the finite-temperature optimum and its associated end states.

The exact lattice solution also resolves the apparent vanishing penetration length in the earlier linearized treatment~\cite{Medina2024}. At a generic finite-momentum gap closing, the Majorana end state instead delocalizes. We identify the breakdown of the first-order expansion and recover this divergence by retaining the quadratic normal-state dispersion. Combining this end-state solution with current optimization determines the localization length, end-site weight, and end-to-end splitting along $Q_{\max}(T)$. Cooling can increase the maximum current while extending the end states farther into the wire. Our semiconductor-wire calculation identifies a window with separated end states and a finite equilibrium occupation correction for complementary end probes and slow phase-response measurements.

\section{Current-carrying Kitaev chain}
\label{sec:model}

We will consider the simplest model that contains the ingredients needed to address the main question in the previous section. Let~$c_n$ be the annihilation operator of a fermion at site $n$ of a chain with $L$ sites. The real-space Hamiltonian is
\begin{equation}
\begin{aligned}
H={}&-\mu\sum_{n=1}^{L}c_n^\dagger c_n\\
&-\sum_{n=1}^{L-1}\Big[t c_n^\dagger c_{n+1}
+\Delta e^{iQ(n+1/2)}c_n^\dagger c_{n+1}^\dagger
+\mathrm{H.c.}\Big].
\end{aligned}
\label{eq:realspace}
\end{equation}
The hopping $t>0$ sets the amplitude for motion between sites, the chemical potential $\mu$ controls filling, and $\Delta$ sets the pairing strength. The pair phase is assigned to the bond center, $n+1/2$; it increases by $Q$ from one bond to the next. Thus $Q$ is our current-control parameter. We take $0<\Delta<t$ and hold $\Delta$ fixed, as appropriate when a sufficiently rigid nearby superconductor supplies the pairing. The calculation first isolates the wire's contribution; the parent superconductor and circuit enter when we discuss measurements.

To find how current changes the excitation energies, it is convenient to make the pairing uniform. Consider the gauge transformation $c_n=e^{iQn/2}\tilde c_n$. The pair phase then cancels, and the hopping becomes $-t e^{iQ/2}\tilde c_n^\dagger\tilde c_{n+1}$. This is a change of representation of the same Hamiltonian. We now drop the tilde and Fourier transform to momentum $k$. Pairing mixes an electron with a hole, the absence of an electron, so the excitation problem is a two-by-two matrix acting on $(c_k,c^\dagger_{-k})^T$. This Bogoliubov--de Gennes Hamiltonian matrix is

\begin{align}
\mathcal H(k,Q)&=\epsilon_0\tau_0+d_z\tau_z+d_y\tau_y,\label{eq:H}\\
\epsilon_0&=2t\sin k\sin(Q/2),\qquad d_y=2\Delta\sin k,\nonumber\\
d_z&=-2t\cos k\cos(Q/2)-\mu.\nonumber
\end{align}
Here $\tau_y,\tau_z$ are Pauli matrices in the electron--hole basis and $\tau_0$ is the identity. The term $d_z$ describes motion and filling, $d_y$ mixes electrons and holes through pairing, and $\epsilon_0$ shifts both energies by the same amount. This current-induced energy shift is often called the Doppler shift. With $E=(d_z^2+d_y^2)^{1/2}$, the eigenvalues are $E_\pm=\epsilon_0\pm E$. Their relation $E_-(k)=-E_+(-k)$ expresses the electron--hole description of the same excitations. We therefore count $E_+$ once over the full momentum interval when computing thermal quantities.

For $|\mu|<2\sqrt{t^2-\Delta^2}$, the first gap closing at positive $Q$ occurs at~\cite{Medina2024}
\begin{equation}
\begin{aligned}
Q_c&=2\arcsin(\Delta/t),\qquad 0<k_*<\pi,\\
\cos k_*&=-\frac{\mu}{2\sqrt{t^2-\Delta^2}}.
\end{aligned}
\label{eq:critical}
\end{equation}
The physical branch $E_+$ touches zero at momentum $-k_*$. Near this point, $g$ gives the rate at which the gap decreases with $Q$, and $\kappa$ gives the energy cost of moving away from the minimum in momentum:
\begin{equation}
\begin{aligned}
E_+(k,Q)&=g(Q_c-Q)+\kappa(k+k_*)^2+\cdots,\\
g&=\sqrt{t^2-\Delta^2}\,\sin k_*,\\
\kappa&=\frac{(t^2-\Delta^2)\sin k_*}{\Delta}.
\end{aligned}\label{eq:soft}
\end{equation}
The first term is the leading gap estimate, which we write as $r=g(Q_c-Q)$ throughout the thermal formulas. Increasing $Q$ lowers this energy, whereas moving away from $-k_*$ costs the additional energy $\kappa(k+k_*)^2$. These two features of the spectrum determine both the current response and the Majorana length. The exact minimum is $m(Q)=\min_kE_+(k,Q)$: $m(Q)\simeq r$ near the closing, and $m(Q)>0$ is the bulk excitation gap on the gapped side. Beyond the closing, $m(Q)<0$ identifies newly occupied states while the physical gap $\min_k|E_+|$ remains zero. We use the quadratic expansion away from the endpoints $k_*=0,\pi$.

The passage of this minimum through zero is a Lifshitz transition: it changes which quasiparticle states are occupied. Here a quasiparticle is an excitation containing both electron and hole amplitudes. Before the closing, the gapped chain supports Majorana end states for $|\mu|<2t\cos(Q/2)$~\cite{Kitaev2001,Medina2024}. The current-driven transition takes this wire into a state with arbitrarily low-energy bulk excitations while its pairing remains finite. The physical change is the loss of the energy gap that isolates the end states, rather than a transition between two different gapped phases.

\section{Equilibrium stiffness near the Lifshitz point}
\label{sec:stiffness}

We next use these energies to find the current and how it changes when $Q$ is increased. At fixed temperature and chemical potential, the appropriate free-energy quantity is the grand potential per site,
\begin{equation}
\Omega=-\frac{\mu}{2}-T\int_{-\pi}^{\pi}\frac{\dd k}{2\pi}
\ln\!\left[2\cosh\frac{E_+(k,Q)}{2T}\right].
\label{eq:Omega}
\end{equation}
We define the reduced current $j=\partial_Q\Omega$, the physical current $I=(2e/\hbar)j$ with $e>0$, and the phase stiffness $D=\partial_Qj$. The stiffness is the slope of the current--phase-gradient relation: it tells us how much extra current a small increase in $Q$ produces. We separate the contribution from the closing minimum from the smooth background. Evaluating the thermal integral exactly for the quadratic low-energy spectrum in Eq.~\eqref{eq:soft}, we obtain the leading singular contributions:
\begin{align}
\Omega_{\mathrm{s}}&=\frac{T^{3/2}}{2\sqrt{\pi\kappa}}
\Li_{3/2}(-e^{-r/T}),\nonumber\\
D_{\mathrm{s}}&=\frac{g^2}{2\sqrt{\pi\kappa T}}
\Li_{-1/2}(-e^{-r/T}),\label{eq:singular}
\end{align}
The numbers $3/2$ and $-1/2$ specify the orders of the polylogarithm $\Li$, the function obtained by integrating the thermal occupations. In the Supplemental Material, we derive the integral forms and low-temperature limits~\cite{Supplement}.

An equivalent response form makes this anomaly explicit. Writing $n_\qp=\partial_r\Omega_{\mathrm{s}}$, the leading quasiparticle contributions obey $j_{\mathrm{s}}=-g n_\qp$ and $D_{\mathrm{s}}=g^2\partial_r n_\qp$. At $r=0$, in the long-wire limit, the quasiparticle current vanishes as $-\sqrt T$, while its phase-gradient derivative diverges as $-T^{-1/2}$. The total current remains finite. The growing response measures the sensitivity of the diminishing quasiparticle population to a small phase-induced gap change and requires bulk quasiparticle-number equilibration.

The stiffness anomaly identified here is a \emph{universal equilibrium anomaly of one-dimensional quadratic ($z=2$) Lifshitz criticality}. Within the clean quasiparticle description of Eq.~\eqref{eq:soft}, its negative sign, $T^{-1/2}$ exponent, and scaling function of $r/T$ follow from the quadratic minimum and Fermi statistics, while $g$ and $\kappa$ set the model-dependent amplitude. This result applies when an isolated closing minimum couples linearly to the phase gradient, the pairing amplitude and chemical potential are held fixed, and quasiparticle occupations can equilibrate. Independent closing minima contribute additively.

The same one-dimensional dilute-particle thermodynamics underlies the field-driven magnetization onset studied by Sachdev, Senthil, and Shankar~\cite{SachdevSenthilShankar1994}, whose dilute-boson fixed point has the free-fermion density scaling function. Here the phase gradient couples to the excitation gap, so the corresponding susceptibility appears as a negative contribution to the stiffness.

Equation~\eqref{eq:singular} describes the vicinity of the gap closing and retains $r=g(Q_c-Q)$. At $Q=Q_c$, we have $r=0$, so both polylogarithm arguments become $-1$. The values $\Li_{3/2}(-1)\simeq-0.765147$ and $\Li_{-1/2}(-1)\simeq-0.380105$ set the leading low-temperature behavior: $\Omega_{\mathrm{s}}$ has a nonanalytic contribution proportional to $-T^{3/2}$, while $D_{\mathrm{s}}$ diverges as $-T^{-1/2}$. This divergent slope of the current is the equilibrium current-response anomaly we find. The long-wire limit is taken before $T\to0^+$; cooling at a fixed $Q<Q_c$ instead gives exponentially small thermal corrections.

These singularities can be understood qualitatively as follows. At $Q=Q_c$, an excitation at momentum $k$ costs energy $\kappa(k+k_*)^2$. Temperature appreciably populates states with energies of order $T$ or less, so the available momentum range is of order $\sqrt{T/\kappa}$. The number of such excitations per site, $n_\qp=\partial_r\Omega_{\mathrm{s}}$, consequently falls as $\sqrt T$ on cooling. The grand-potential integral contains one additional factor of $T$, giving the $-T^{3/2}$ contribution. There is a competing effect: the Fermi occupation $1/(e^{E_+/T}+1)$ changes over an energy interval of order $T$. Its sensitivity to a small energy shift therefore grows as $1/T$. Multiplying the shrinking momentum range by this growing sensitivity gives $D_{\mathrm{s}}\propto-\sqrt T/T=-T^{-1/2}$.

The low-energy excitations carry a reduced current $-g n_\qp$, opposite to the imposed flow. Increasing $Q$ lowers the excitation energy, creates more thermal excitations, and increases their contribution opposite to the imposed current. Thus the excitations reduce the slope of the total current even though their density tends to zero. This is the striking equilibrium anomaly: \emph{cooling removes excitations but amplifies their effect on the current response at the gap closing.} Finite-size properties of quadratic critical spectra are established~\cite{WangSedrakyan2022}; here this universal occupation response supplies the mechanism for the optimized-current crossover and its connection to end-state localization.

\begin{figure*}[t]
\centering
\includegraphics[width=\textwidth]{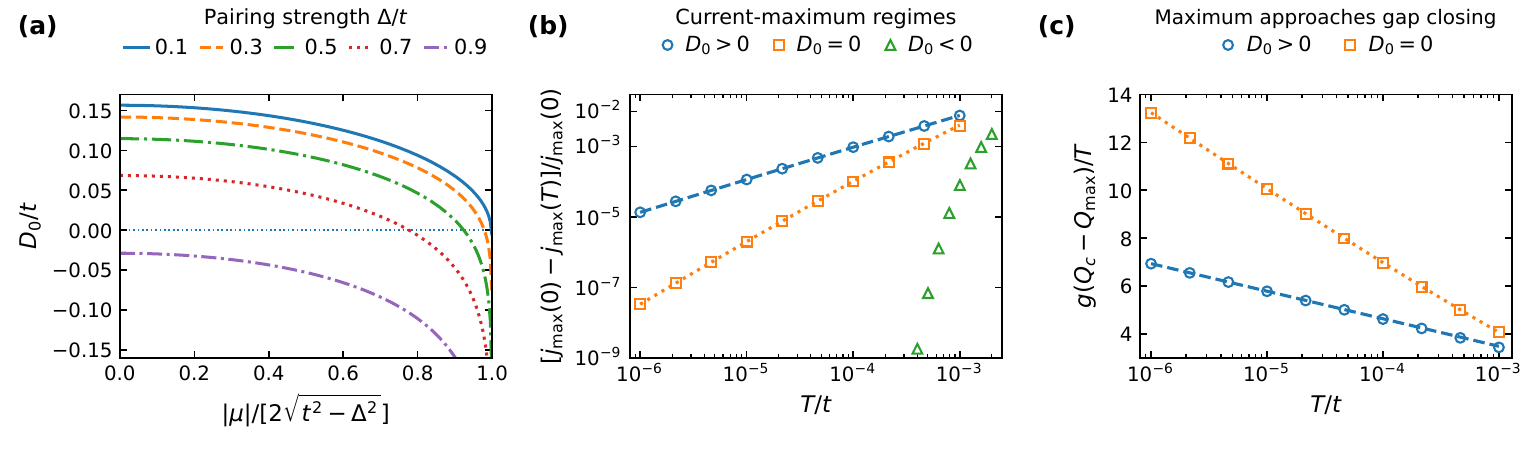}
\caption{\textbf{Optimized-current crossover near the Lifshitz point.} (a) We calculate the background current slope $D_0$ at the gap closing for the pairing strengths shown above the panel. A positive value means the current is still rising there; a negative value means it has peaked at a smaller phase gradient. (b) We show how much the maximum current falls on heating, divided by its zero-temperature value. The three examples have $\Delta=0.3t$ and $\mu=-0.5t$ ($D_0>0$), $\mu=-\mu_*$ with $\mu_*\simeq1.868t$ ($D_0=0$), or $\mu=-1.89t$ ($D_0<0$). Symbols are our full lattice calculations; dashed and dotted curves are the predictions in Eqs.~\eqref{eq:positive} and \eqref{eq:marginal}, with no fitted coefficients. Their different temperature dependences come from different background slopes. The $D_0<0$ example retains a finite gap at its maximum, making the current reduction exponentially small on cooling. (c) We show the gap at the maximum, to leading order, in units of temperature: $g(Q_c-Q_{\max})/T$. This ratio grows on cooling even as the maximum moves toward the gap closing. We checked numerically that the full lattice results approach the predicted low-temperature laws.}
\label{fig:transport}
\end{figure*}

\section{Optimized-current crossover}
\label{sec:current_crossover}

The thermal correction competes with the current already present at zero temperature. We call this the background current. Its slope varies smoothly through the closing because the two matrix eigenvalues remain separated by $2E$. On the gapped side at zero temperature, the Doppler term cancels between opposite momenta. The background stiffness is therefore
\begin{equation}
D_\reg(Q,0)=-\frac12\int_{-\pi}^{\pi}\frac{\dd k}{2\pi}\,\partial_Q^2 E(k,Q).
\label{eq:Dreg}
\end{equation}
Near the gap closing,
\begin{equation}
\begin{aligned}
D_\reg(Q,0)&=D_0+B(Q_c-Q)+\cdots,\\
D_0&=D_\reg(Q_c,0).
\end{aligned}
\label{eq:background}
\end{equation}
Here $D_0$ is the background current slope at the closing, and $B=-\partial_QD_\reg|_{Q_c}$ describes how that slope changes as we approach it; $B>0$ in the cases studied below. The current is still rising at the closing when $D_0>0$, is locally flat when $D_0=0$, and has already turned downward when $D_0<0$. These three shapes of the background current give the three temperature laws.

At each temperature we increase the same phase increment $Q$ along every bond, starting from zero, and calculate the resulting current curve. Let $Q_{\max}(T)$ be the position of its maximum and $j_{\max}(T)=j(Q_{\max},T)$ its value in our reduced units. The physical maximum is $I_{\max}(T)=(2e/\hbar)j_{\max}(T)$. We seek how much this maximum falls on heating, $I_{\max}(0)-I_{\max}(T)$; the same temperature law holds for $j_{\max}(0)-j_{\max}(T)$. A scan of the complete curve identifies the relevant maximum in every example. This calculation holds the pairing strength and spatial phase profile fixed. To predict the current at which an actual device becomes resistive, one must also include the parent superconductor and the processes that change the phase profile.

For the two cases in which $Q_{\max}(T)$ approaches $Q_c$, the maximum at low temperature lies just below the closing, where the gap is still much larger than $T$. Excitation probabilities are then exponentially small, proportional to $e^{-r/T}$. At a smooth current maximum the slope is zero: the negative thermal contribution exactly balances the positive background. Using $r=g(Q_c-Q_{\max})$ gives
\begin{equation}
D_0+B(Q_c-Q_{\max})
=\frac{g^2}{2\sqrt{\pi\kappa T}}
 e^{-g(Q_c-Q_{\max})/T}.
\label{eq:balance}
\end{equation}
The equation directly determines how far the current maximum lies below the gap closing. We use the full expression in Eq.~\eqref{eq:singular} when the gap is comparable to $T$, and the full lattice spectrum when the maximum lies farther from $Q_c$.

For $D_0>0$, the thermal contribution must cancel a finite background slope. To leading order,
\begin{equation}
\begin{aligned}
Q_c-Q_{\max}&\simeq\frac{T}{g}\ln\frac{g^2}{2D_0\sqrt{\pi\kappa T}},\\
j_{\max}(0)-j_{\max}(T)&\simeq D_0\left(Q_c-Q_{\max}+\frac{T}{g}\right).
\end{aligned}\label{eq:positive}
\end{equation}
The first term in the current loss comes from moving the maximum below $Q_c$; the second is the opposing quasiparticle current at that maximum. The temperature scale is explicitly
\begin{equation}
T_* = \frac{g^4}{4\pi\kappa D_0^2}\qquad(D_0>0).
\label{eq:Tpositive}
\end{equation}
Thus the logarithm in Eq.~\eqref{eq:positive} is $\tfrac12\ln(T_*/T)$, and the current reduction is $D_0T[\ln(T_*/T)+2]/(2g)$. Its leading behavior is $T\ln(T_*/T)$. The logarithm appears because an exponentially small occupation must balance a finite background slope. Here $T_*$ is a scale fixed by the model, not a transition temperature.

At $D_0=0$, that background slope vanishes at the closing. Its next change, set by $B$, controls the maximum. The solution uses the real Lambert function, defined by $W(z)e^{W(z)}=z$:
\begin{equation}
\begin{aligned}
Q_c-Q_{\max}&\simeq\frac{T}{g}W\!\left(\frac{g^3}{2B\sqrt{\pi\kappa}\,T^{3/2}}\right),\\
j_{\max}(0)-j_{\max}(T)&\simeq\frac B2(Q_c-Q_{\max})^2\\
&\quad+\frac{BT}{g}(Q_c-Q_{\max}).
\end{aligned}\label{eq:marginal}
\end{equation}
In this case the logarithmic scale is
\begin{equation}
T_* = \left(\frac{g^3}{2B\sqrt{\pi\kappa}}\right)^{2/3}
\qquad(D_0=0).
\label{eq:Tmarginal}
\end{equation}
The argument of the Lambert function $W$ in Eq.~\eqref{eq:marginal} is $(T_*/T)^{3/2}$. For $T\ll T_*$, the leading term of $W$ is $\tfrac32\ln(T_*/T)$, giving a current reduction $9BT^2\ln^2(T_*/T)/(8g^2)$; Eq.~\eqref{eq:marginal} also retains the smaller logarithmic corrections. We call this the marginal case because it separates the two types of maximum. The changed temperature power comes from the flatter background current, while the excitation energy still rises quadratically with momentum. At finite temperature this behavior also influences nearby parameters, over a range of $D_0$ of order $B(Q_c-Q_{\max})$. The two definitions of $T_*$ belong to different limiting balances; the full Eq.~\eqref{eq:balance} connects them.

For $D_0<0$, the current can peak at $Q_0<Q_c$ even at zero temperature. If the exact gap $m(Q_0)$ is positive, an isolated quadratic minimum gives a suppression proportional to $\sqrt T e^{-m(Q_0)/T}$. The gap, its rate of change with $Q$, and the quadratic momentum coefficient are evaluated at $Q_0$. In this regime, the current reaches its maximum while the Majorana end states still have a finite localization length.

Equations~\eqref{eq:balance}--\eqref{eq:marginal} give the optimized-current crossover: the same quadratic critical spectrum supports distinct current-loss laws because the background selects different optimal gaps. This also selects whether the Majorana localization length remains finite or grows on cooling along the optimum, as quantified in Sec.~\ref{sec:current_boundary}. In the zero-temperature limit, our current agrees with the established result~\cite{Medina2024}; we give the matching phase convention and a direct numerical comparison in the Supplemental Material.

In Fig.~\ref{fig:transport}, we test the three temperature laws against the full lattice calculation. At $\Delta=0.3t$, the marginal point is $|\mu_*|\simeq1.868t$, with $B\simeq0.354t$, $g\simeq0.195t$, and $\kappa\simeq0.619t$. At $T=10^{-6}t$, the calculated displacement and current suppression differ from Eq.~\eqref{eq:marginal} by less than $0.04\%$. For $\mu=-1.89t$, by contrast, $Q_0\simeq0.564$ and $m(Q_0)\simeq0.00687t$, while $Q_c\simeq0.609$. We checked the marginal law numerically with $\mu$ tuned to the zero of $D_0$.

At $T=10^{-4}t$, the errors in the current suppression are $0.12\%$ for the $D_0>0$ benchmark and $1.61\%$ at the marginal point. The full expressions in Eqs.~\eqref{eq:positive} and \eqref{eq:marginal} are more accurate than their leading logarithmic powers; the Supplemental Material gives the temperature ranges and tuning conditions.

\begin{figure*}[t]
\centering
\includegraphics[width=\textwidth]{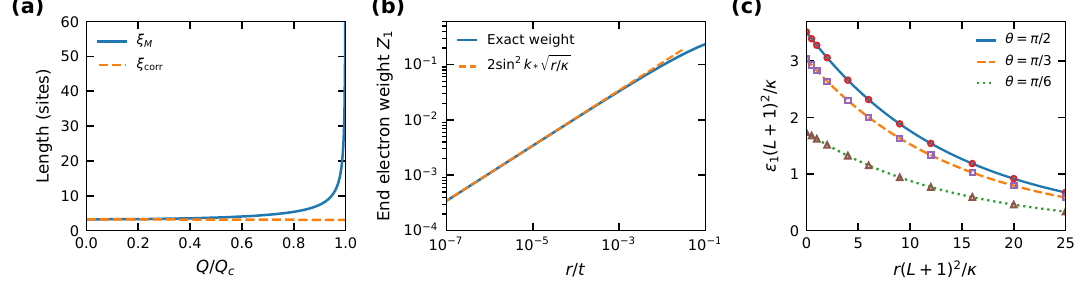}
\caption{\textbf{Exact lattice localization and the finite-length end-state crossover.} (a) We compare the Majorana decay length $\xi_M$ with the zero-temperature range $\xi_{\rm corr}$ of bulk correlations for $\Delta=0.3t$, $\mu=-0.5t$. Keeping $Q$ below $Q_c$ keeps $\xi_M$ finite; only this length grows without bound at the closing. (b) We calculate the electron weight on the first site and compare it with Eq.~\eqref{eq:boundary}. A state confined closer to the end has more weight there. (c) We plot the lowest positive energy $\varepsilon_1$ and the leading gap $r$ in units of $\kappa/(L+1)^2$. Curves are our finite-length prediction; symbols are calculations for $L=400$. We adjust $\mu$ slightly around $-0.5t$ to fix the interference phase $\theta=k_*(L+1)$ modulo $\pi$. When $r(L+1)^2/\kappa\gg1$, the ends couple only exponentially weakly. When this ratio is of order one or smaller, the lowest state extends across the wire.}
\label{fig:boundary}
\end{figure*}

\section{Exact lattice Majorana end states}
\label{sec:lattice_boundary}

The exact lattice solution supplies the end-state properties needed to interpret the optimized-current crossover. For $Q<Q_c$ and $|\mu|<2\sqrt{t^2-\Delta^2}$, a wire extending indefinitely from one end supports a zero-energy state. We solve the site-by-site equations for its localization length directly:
\begin{equation}
\xi_M^{-1}=\frac12\ln\!\left[
\frac{t\cos(Q/2)+\sqrt{\Delta^2-t^2\sin^2(Q/2)}}
{t\cos(Q/2)-\sqrt{\Delta^2-t^2\sin^2(Q/2)}}\right].
\label{eq:rho}
\end{equation}
The wavefunction is a fixed two-component electron--hole vector times $e^{-n/\xi_M}\sin(k_*n)$. Its amplitude decays over the distance $\xi_M$, so this length directly measures how far the state reaches into the wire. Its probability decays over $\xi_M/2$. Oscillations and overlap between opposite ends are familiar from exact chain and nanowire studies~\cite{Leumer2020,Hegde2016,DasSarma2012}. Here the same $g$ and $\kappa$ that determine the current anomaly also fix the limiting end-state behavior:
\begin{equation}
\xi_M\simeq\sqrt{\frac\kappa r},\qquad
Z_1\simeq2\sin^2k_*\sqrt{\frac r\kappa}.
\label{eq:boundary}
\end{equation}
The quantity $Z_1$ is the squared electron amplitude on the first site after the full state is normalized. It sets the local weight available to an electron probe at that end. In the Supplemental Material, we derive this weight from the normalized wavefunction and check it independently using the end-site Green function, which describes how an electron added there propagates~\cite{Sancho1985}. Both limits require nonzero $\sin k_*$.

For a wire of $L$ sites, well-separated end states require $L+1\gg\xi_M$. Near the gap closing, our result makes this a condition on the phase gradient,
\begin{equation}
g(Q_c-Q)\gg\frac{\kappa}{(L+1)^2}.
\label{eq:localizedwindow}
\end{equation}
Keeping a sufficient gap therefore keeps each state close to its own end, even with a current flowing. At fixed $Q$ and pairing strength, the localization length is independent of temperature in this model. Choosing $T\ll m(Q)$ additionally suppresses thermal excitation of the bulk; spatial confinement and thermal isolation are separate requirements.

In Fig.~\ref{fig:boundary}(b), we show how the end-site weight increases when the gap is kept farther from closing, as predicted by Eq.~\eqref{eq:boundary}. A state confined to fewer sites has more weight available to a local probe. Local weight sets the available coupling to an end probe; it does not by itself fix the height of a conductance peak. An ideal isolated zero mode can still produce resonant Andreev reflection~\cite{Law2009}, the conversion of an incoming electron into a reflected hole. Its resonance narrows as the probe's overlap with the state decreases. Temperature, contact coupling, and overlap with the other end then determine the observed peak~\cite{Prada2020,Leumer2021}. The wavefunction result separates this geometrical loss of weight from the additional physics of a contact.

The growing Majorana localization length does not require every bulk correlation length to grow. At zero temperature, below $Q_c$, the occupied bulk states depend on $d_y$ and $d_z$, but not on the identity term $\epsilon_0$. Correlations between two sites at the same time describe this occupied-state structure. In Fig.~\ref{fig:boundary}(a), we compare the two lengths and show that the bulk correlation range stays finite even as the end-state length grows~\cite{MedinaCorr2024}. The two lengths answer different questions: how far bulk correlations extend and how far an end state reaches into the wire. Beyond $Q_c$, new quasiparticle states become occupied and the bulk correlations change as well.

Universal finite-size scaling linked to Majorana end states also occurs near tricriticality in coupled chains~\cite{WangSedrakyan2020}. For a chain of $L$ sites, the walls are at $0$ and $L+1$. Near the closing, in the scaling regime and with the ends well separated, their overlap produces the energy splitting
\begin{equation}
\varepsilon_M\simeq4r\,e^{-(L+1)\sqrt{r/\kappa}}
\big|\sin[k_*(L+1)]\big|.
\label{eq:splitting}
\end{equation}
The sine factor expresses interference between the oscillating wavefunctions: destructive interference can make a splitting small even without strong spatial separation. In Fig.~\ref{fig:boundary}(c), we follow the low-lying levels from exponentially weakly coupled end states to levels of order $\kappa/(L+1)^2$ as the gap closes. The equation selecting the allowed levels at the closing, also encountered in the vibration problem of an elastic beam, has an antecedent in Ref.~\cite{WangSedrakyan2022}. The open-chain calculation here retains both the distance $r$ from the closing and the interference phase, allowing us to follow this level crossover along the current maximum.

\section{Continuum limit and localization at maximum current}
\label{sec:current_boundary}

The lattice result resolves the apparent vanishing penetration length of the earlier linearized treatment. Equation~(51) of Ref.~\cite{Medina2024}, written with our phase increment, gives
\begin{equation}
\lambda_{\rm lin}=\frac{\sqrt{\Delta^2-t^2\sin^2(Q/2)}}
{t\cos(Q/2)-|\mu|/2}.
\label{eq:linear}
\end{equation}
At a generic finite-momentum closing, the numerator vanishes while the denominator remains positive, giving $\lambda_{\rm lin}\to0$. The exact lattice result in Eq.~\eqref{eq:rho} instead gives $\xi_M\to\infty$: the end state loses spatial confinement as the bulk gap closes. Neither a factor of two in $Q$ nor the distinction between amplitude and probability decay changes these limits.

The first-order boundary equation keeps only terms linear in momentum near $k=0$ or $\pi$. Its vanishing length requires a complex momentum outside that expansion's small-momentum range, where the discarded quadratic normal-state term becomes essential. Restoring this term gives oscillatory solutions whose decay rate tends to zero, in agreement with the lattice result. The Supplemental Material derives both equations and quantifies the breakdown of the linearization. This correction establishes the loss of spatial isolation that must be included when assessing the current optimum.

Combining the optimized-current balance, Eq.~\eqref{eq:balance}, with the lattice end-state result, Eq.~\eqref{eq:boundary}, gives a quantitative relation between transport and localization:
\begin{equation}
\begin{aligned}
\xi_M(Q_{\max},T)&\simeq\sqrt{\frac\kappa{g(Q_c-Q_{\max})}},\\
Z_1(Q_{\max},T)&\simeq2\sin^2k_*\sqrt{\frac{g(Q_c-Q_{\max})}\kappa}.
\end{aligned}\label{eq:operating}
\end{equation}
For $D_0<0$, the maximum tends to $Q_0<Q_c$ and the localization length stays finite on cooling. For $D_0>0$ and $D_0=0$, following the rising current maximum instead gives $\xi_M\propto[T\ln(T_*/T)]^{-1/2}$ and $Z_1\propto[T\ln(T_*/T)]^{1/2}$ to leading logarithmic order. The scales $T_*$ are given by Eqs.~\eqref{eq:Tpositive} and \eqref{eq:Tmarginal}, respectively. Equation~\eqref{eq:splitting} then fixes the overlap energy while the ends remain well separated. Thus the optimized-current crossover has a corresponding end-state signature in the decay length, local weight, and finite-length splitting. At finite length, Eq.~\eqref{eq:localizedwindow} sets how far below the closing the phase gradient must remain to preserve separated end states.

\section{Relaxation, charge constraints, and stability}
\label{sec:response}

The origin of the stiffness anomaly also tells us how to observe it. A small uniform change $\delta Q$ in the phase gradient shifts the energy of each low-energy excitation by $-g\,\delta Q$. To leading order, all of these states therefore shift together. Redistributing a fixed number among them cannot produce the large response; their total number must change.

Let $D_\fr$ be the current slope when the number of quasiparticles in each state is held fixed, and $D_\eq$ the slope after the occupations have adjusted to equilibrium. Their leading difference is $D_{\mathrm{s}}$. A rate equation with quasiparticle-number relaxation time $\tau_N$ gives, for angular frequency $\omega$ and time dependence $e^{-i\omega t}$,
\begin{equation}
D^R(\omega)=D_\fr+\frac{D_{\mathrm{s}}}{1-i\omega\tau_N}.
\label{eq:dynamic}
\end{equation}
The superscript $R$ identifies a response that follows the applied change. The denominator describes the familiar delay of a relaxing population, known as Debye relaxation~\cite{Smith2020}. Here its strength is enhanced by the quadratic excitation minimum. The time $\tau_N$ is an input that describes exchange or recombination of excitations through an environment. We show in the Supplemental Material that redistributing a fixed total number between states gives only a smaller $T^{3/2}$ correction at the closing in this chain~\cite{Supplement}.

Slow measurements, $\omega\tau_N\ll1$, recover the equilibrium anomaly. Fast measurements suppress its in-phase, nondissipative part by $1/[1+(\omega\tau_N)^2]$. The out-of-phase response $-\operatorname{Im}D^R$ is largest at $\omega\tau_N=1$; the dissipative conductivity contains an additional $1/\omega$ and need not peak there. A frequency sweep can therefore distinguish an occupation response from the response of levels whose populations are fixed. The relevant times depend on which process changes the occupations: two excitations can recombine, existing excitations can exchange energy, or a process can change whether a stored fermionic level is occupied~\cite{Kaplan1976,Rainis2012}. Measuring these rates separately identifies the appropriate $\tau_N$. A quasiparticle density specifies an occupation count; predicting unwanted changes of the stored parity additionally requires the coupling to the environment.

Equation~\eqref{eq:dynamic} describes frequencies below the threshold for creating a pair of quasiparticles with zero total momentum, with the pairing strength fixed by the parent. That creation energy is $E_+(k)+E_+(-k)=2E(k)$: the opposite Doppler shifts cancel. The energy required for this optical process can therefore stay finite while the lowest single-excitation gap closes. When the pairing amplitude and phase also respond, their changes and the electromagnetic potentials must be treated consistently~\cite{Moor2017,WangHiggs2025}. A stable equilibrium amplitude follows a minimum of the full free energy; we derive the corresponding stability test in the Supplemental Material. The parent's contribution to the current slope then helps determine the maximum current of the complete device.

At fixed chemical potential in the thermodynamic limit, finite amplitude rigidity and nonzero $\partial_\Delta r$ imply that the negative singular curvature eventually destabilizes a self-consistent closing on cooling. The Supplemental Material gives a zero-temperature energy argument as well as the Hessian criterion; the location of an earlier first-order transition depends on the full free energy.

Charge control provides another experimental choice. On an electrically isolated superconducting island, the energy cost of adding charge can constrain the electron number~\cite{vanHeck2016,LutchynGlazman2017}. At fixed electron density, adjusting $\mu$ changes the stiffness by $-\Omega_{Q\mu}^2/\Omega_{\mu\mu}$; subscripts denote derivatives. In this chain the critical excitation has equal electron and hole weight and hence zero net charge: $d_z(-k_*,Q_c)=0$ and $\partial_\mu m(Q_c)=0$. The leading $T^{-1/2}$ term therefore survives, while the smooth background changes. For a finite island, charging energy and a fixed parity sector can additionally affect occupations. For a general multiband wire, neutrality must also be checked rather than assumed.

At fixed total parity, an equilibrating fermionic level formed by the Majorana end states reproduces the unrestricted bulk response when its splitting and phase derivatives are negligible. Freezing that level fixes bulk parity and suppresses the number-fluctuation contribution in the dilute finite-island limit. The parity-projected calculation in the Supplemental Material distinguishes these limits: conserving total parity alone does not keep the stored occupation fixed.

\section{Semiconductor nanowire and experimental conditions}
\label{sec:nanowire}

To connect the chain to a semiconductor wire, we retain the electron spin, its coupling to motion, and its energy splitting in a magnetic field. These are the ingredients of the Rashba--Zeeman model~\cite{Lutchyn2010,Oreg2010,Stanescu2011}, in which we calculate the same low-energy response. Its normal-state matrix approaches $[\hbar^2k^2/(2m^*)-\mu]\sigma_0+\alpha k\sigma_y+V_Z\sigma_x$. Here $m^*$ is the effective mass, $\alpha$ the spin--orbit strength, $V_Z$ the Zeeman energy, and $\sigma_i$ the spin Pauli matrices. We add conventional induced pairing of strength $\Delta_{\rm ind}$ between opposite spins and represent the model on a fine spatial grid. In the Supplemental Material, we give the full Hamiltonian matrix and derive the band-energy derivatives used in the calculation.

For $\hbar^2/(2m^*)=1465\,\mathrm{meV\,nm^2}$, $\alpha=20\,\mathrm{meV\,nm}$, $\Delta_{\rm ind}=0.25\,\mathrm{meV}$, $\mu=0$, and $V_Z=0.40\,\mathrm{meV}$, the finite-momentum minimum closes at $Q_c\simeq8.07\,\mu\mathrm m^{-1}$. A $5$-nm lattice gives $g\simeq21.0\,\mathrm{meV\,nm}$ and $\kappa\simeq3.77\times10^3\,\mathrm{meV\,nm^2}$. Using $10$ nm instead changes $Q_c$ by about $0.14\%$. The singular stiffness agrees with Eq.~\eqref{eq:singular} to about $0.1\%$ at $T=0.2\,\mu\mathrm{eV}$ and $0.8\%$ at $20$ mK. An independent calculation of spatially decaying solutions gives $\xi_M\simeq\sqrt{\kappa/r}$ near the closing. The low-energy mechanism therefore survives in this spinful model, although its coefficients and gate dependence need not match those of the special spinless chain.

Here the critical mode has $\partial_\mu m\simeq-0.130$, so it is not exactly charge neutral. Under an ideal fixed-density constraint, the leading singular curvature cancels through the chemical-potential adjustment; the quoted nanowire stiffnesses retain the stated fixed-$\mu$ convention. We derive this distinction in the Supplemental Material.

\begin{table}[!htbp]
\caption{A model window with spatially separated end states and an appreciable equilibrium response. Band parameters are given in the text. The frequency estimate assumes $\tau_N=10\,\mu\mathrm s$ and a linewidth of $0.01\,\mu\mathrm{eV}$. These are illustrative conditions.}
\label{tab:window}
\begin{ruledtabular}
\begin{tabular}{lc}
Quantity & Value\\
$L_{\rm phys}$ & $20\,\mu\mathrm m$\\
Temperature & $20$ mK $=1.72\,\mu\mathrm{eV}$\\
$Q/Q_c$ & $0.949$\\
Exact gap $m(Q)$ & $8.62\,\mu\mathrm{eV}$\\
$\pi^2\kappa/L_{\rm phys}^2$ & $0.093\,\mu\mathrm{eV}$\\
$\xi_M$; $L_{\rm phys}/\xi_M$ & $0.67\,\mu\mathrm m$; $29.7$\\
$D_\eq$; $D_\fr$ & $3.03$; $3.36\,\mathrm{meV\,nm}$\\
$\omega/(2\pi)$; $\omega\tau_N$ & $1$ kHz; $0.063$\\
\end{tabular}
\end{ruledtabular}
\end{table}

Three requirements must be met together. Many energy levels must lie within the thermal energy range so that a smooth spectrum describes the occupations; the end states must remain well separated; and occupations must have time to follow the measurement. With physical length $L_{\rm phys}$ and $Q$ in inverse length, sufficient conditions are
\begin{equation}
\frac{\pi^2\kappa}{L_{\rm phys}^2}\ll T\ll E_{\rm quad},\qquad
\frac{L_{\rm phys}}{\xi_M}\gg1,\qquad \omega\tau_N\ll1,
\label{eq:window}
\end{equation}
where $E_{\rm quad}$ is the energy range of the quadratic approximation. The factor $\pi^2$ gives a conservative level-spacing estimate; individual levels also depend on boundary interference. To keep the end states separated in energy from bulk excitations, their splitting and the broadening of each level should be small compared with $m(Q)>0$. Requiring weak thermal excitation adds the upper bound $T\ll m(Q)$. The temperature interval for this joint continuum-response and end-state test is therefore $\pi^2\kappa/L_{\rm phys}^2\ll T\ll\min[m(Q),E_{\rm quad}]$, together with the length and relaxation conditions in Eq.~\eqref{eq:window}. The lower temperature bound belongs to the continuum-response approximation, not to the existence of localized Majorana end states.

In Table~\ref{tab:window}, we give an illustrative model point satisfying these conditions on the gapped side, at exact gap $m(Q)=5T$. For $L_{\rm phys}=20\,\mu\mathrm m$ and $20$ mK, the level-spacing estimate is $0.093\,\mu\mathrm{eV}$, about nineteen times below $T$. The decay length is $0.67\,\mu\mathrm m$, leaving almost thirty decay lengths between the ends. The calculated wire stiffness remains positive, while changing occupations reduces it by about $10\%$. An assumed $\tau_N=10\,\mu\mathrm s$ allows a $1$-kHz probe to recover more than $99\%$ of that equilibrium correction. The relaxation time and level broadening are explicit design assumptions, not measured or microscopically predicted device properties. At this fixed phase gradient, the level-spacing scale corresponds to $1.1$ mK and the bulk gap to $100$ mK. Choosing temperatures well above $1.1$ mK and no higher than $20$ mK lets several closely spaced bulk levels contribute to the small thermal population while maintaining $m(Q)/T\geq5$. The displayed $20$-mK point illustrates this finite separation of scales.

The example identifies concrete experimental demands. The wire must be sufficiently clean and uniform, and the parent must remain superconducting at the required field and phase gradient. The total winding is $QL_{\rm phys}\simeq153$ radians, distributed along the wire rather than across one short weak link. The parent stiffness and electromagnetic energy must be included in the full stability test. Increasing length improves the level-spacing and end-separation conditions, but also makes disorder and spatial variations more important. For comparison, $\hbar v_F=72\,\mathrm{meV\,nm}$, topological gap $70\,\mu\mathrm{eV}$, and length $3\,\mu\mathrm m$ give $\pi^2\kappa/L_{\rm phys}^2\simeq41\,\mu\mathrm{eV}$, above the thermal energy at $20$ mK. That short wire requires a calculation of discrete levels.

There is also a useful tradeoff. The largest response occurs near $r\lesssim T$, where thermal isolation is weak; at $r=0$, an infinite wire has no spatially isolated end state. The example uses $m/T=5$ to retain end-state and thermal isolation at a smaller response. With the assumed $\tau_N$, a GHz probe would see almost none of the equilibrium correction, whereas a slow measurement of the current response to an applied voltage or phase change could. These are different operating conditions for studying gap loss and for preserving isolated end states.

The current slope also sets the kinetic inductance, the inductive response associated with the motion of the charge carriers. For a uniform segment, its inverse is $L_{\rm kin}^{-1}=(2e/\hbar)^2D/L_{\rm phys}$, with $D$ in energy times length. A parallel parent adds its own stiffness and reduces the fractional wire signal. The $10\%$ correction in Table~\ref{tab:window} is therefore a wire response, not a predicted $10\%$ resonator shift. An absolute shift also requires the segment's contribution to the circuit inductance and the measured relaxation time. Combining bulk-gap spectroscopy, an end probe, and a frequency-dependent phase measurement would test the three parts of the theory separately.

Where a stable hybrid maximum remains near the wire closing, the combined regular stiffness $D_{\rm p}+D_{\rm w,reg}$ replaces the wire background in the balance equation. A calibrated frequency difference across the number-relaxation scale can isolate $D_{\mathrm{s}}$ if the parent background is smooth. At the illustrative operating point, $g\,\delta Q=0.1T$ gives an equilibrium wire signal of about $1.3\,\mathrm{pA}$; its resolution depends on the circuit and noise. The Supplemental Material quantifies the parent constraints and this signal.

\section{Conclusions and outlook}
\label{sec:conclusions}

The optimized-current crossover and the exact lattice end-state solution together give a quantitative account of supercurrent and Majorana isolation. The equilibrium current-response anomaly identified here grows in magnitude on cooling even as the thermal quasiparticle density vanishes: at the quadratic closing in the long-wire limit, $n_\qp\propto\sqrt T$ while $D_{\mathrm{s}}\propto-T^{-1/2}$. The background current slope selects the thermal current-loss law and the optimal gap. Together with the wire length and interference phase, that gap determines the end-state extent, local weight, and finite-length overlap. The lattice solution resolves the apparent vanishing penetration length of the linearized treatment~\cite{Medina2024}: the generic finite-momentum closing delocalizes the end state, and retaining quadratic dispersion recovers this divergence. Consequently, following a gap-closing current maximum on cooling increases the current while weakening spatial isolation, whereas a maximum with a finite gap retains a finite localization length. These linked predictions can be tested by combining current optimization with end-state spectroscopy under the temperature, length, and relaxation conditions identified here.

A complete device calculation can identify parent materials and circuits that permit a stable approach to the wire closing, including self-consistent pairing and phase slips. Finite-island kinetics, charging constraints, and nonequilibrium injection determine which occupation response is reached. Quantifying disorder and finite-size cutoffs will establish the accessible scaling window~\cite{Hegde2016}. Interactions, additional channels, and endpoint closings require extensions of the present low-energy theory~\cite{Wang2023,Maiellaro2026}. Magnetically ordered eigenstates carrying energy current in spin-$1/2$ Heisenberg and spin-$1$ Babujian--Takhtajan chains provide complementary interacting settings for exploring the relation between current, order, and low-energy excitations near Lifshitz transitions~\cite{Sedrakyan2026SSB,JafariZadeh2026BT,Sedrakyan2026InverseTBA, JHEP2024}. Pair-density-wave states, in which the pairing varies in space, offer a related setting where several pairing components and their response must also be determined~\cite{Agterberg2020,WangPDW2026}.


\begin{acknowledgments}
This work was supported by the Armenian Higher Education and Science Committee under the ARPI Remote Laboratory grant 24RL-1C024.
\end{acknowledgments}

%


\makeatletter
\setcounter{section}{0}
\setcounter{subsection}{0}
\setcounter{subsubsection}{0}
\setcounter{equation}{0}
\setcounter{figure}{0}
\setcounter{table}{0}
\setcounter{footnote}{0}
\setcounter{secnumdepth}{3}
\setcounter{tocdepth}{3}
\renewcommand{\theequation}{S\arabic{equation}}
\renewcommand{\thefigure}{S\arabic{figure}}
\renewcommand{\thetable}{S\arabic{table}}
\renewcommand{\theHsection}{supp.\arabic{section}}
\renewcommand{\theHsubsection}{supp.\arabic{section}.\arabic{subsection}}
\renewcommand{\theHsubsubsection}{supp.\arabic{section}.\arabic{subsection}.\arabic{subsubsection}}
\renewcommand{\theHequation}{supp.\arabic{equation}}
\renewcommand{\theHfigure}{supp.\arabic{figure}}
\renewcommand{\theHtable}{supp.\arabic{table}}
\renewcommand{\theHfootnote}{supp.\arabic{footnote}}

\let\arxiv@addcontentsline\addcontentsline
\renewcommand\addcontentsline[3]{%
  \def\arxiv@stream{#1}\def\arxiv@toc{toc}%
  \ifx\arxiv@stream\arxiv@toc
    \arxiv@addcontentsline{stoc}{#2}{#3}%
  \else
    \arxiv@addcontentsline{#1}{#2}{#3}%
  \fi}
\let\arxiv@section\section
\def\section{\@ifstar{\arxiv@starsection}{\arxiv@section}}
\def\arxiv@starsection#1{%
  \let\arxiv@savedcontentsline\addcontentsline
  \let\addcontentsline\@gobblethree
  \arxiv@section*{#1}%
  \let\addcontentsline\arxiv@savedcontentsline
}
\renewcommand\tableofcontents{\section*{Contents}\@starttoc{stoc}}

\def\bibsection{\section*{References}}
\let\thebibliography\NAT@thebibliography
\let\endthebibliography\endNAT@thebibliography

\def\maketitle{%
  \onecolumngrid
  \vspace*{8pt}
  \begin{center}
    {\bfseries Supplemental Material\par}
    \vspace{5pt}
    {\bfseries Supercurrent limits and Majorana localization near a Lifshitz point\par}
    \vspace{10pt}
    {\small T. A.~Sedrakyan, Ke Wang\par}
  \end{center}
  \vspace{10pt}
  \twocolumngrid
}
\makeatother

\maketitle
\vspace{-1em}
We first identify the physical excitations and their thermal occupations. We then find the current maximum, solve for the end-state wavefunction, and ask when an experiment can recover the equilibrium response. We checked the current response and end-state predictions numerically using the full lattice models described below.
\tableofcontents

\section*{Notation and units}
The hopping $t$, pairing amplitude $\Delta$, chemical potential $\mu$, and temperature $T$ are measured in energy units. Whenever a temperature is given in kelvin, its energy is $k_B$ times that value. The spinless-chain lattice spacing is one. The chain contains $L$ sites, and $Q$ is the Cooper-pair phase increment per site. The reduced current is $j=\partial_Q\Omega$, where $\Omega$ is the grand potential per site; the physical current is $I=(2e/\hbar)j$, with $e>0$. The phase stiffness $D=\partial_Qj$ is the slope of the current as the phase gradient increases. Subscripts $\reg$, $\mathrm{s}$, $\eq$, and $\fr$ are descriptive labels for the smooth background, the singular low-energy contribution from the closing gap, equilibrium occupations, and fixed occupations, respectively. In particular, $\mathrm{s}$ in $\Omega_{\mathrm{s}}$, $j_{\mathrm{s}}$, and $D_{\mathrm{s}}$ is not a spin, band, or summation index. The orders of the polylogarithms are written explicitly, for example $\Li_{3/2}$ and $\Li_{-1/2}$. The induced spin-singlet pairing is denoted by $\Delta_{\rm ind}$, and the end-site Green function by $G_{\rm end}$, so neither uses the same label. Derivatives keep $\Delta$, $\mu$, and $T$ fixed unless stated otherwise. Let $j_{\max}(T)$ be the maximum reduced current found by increasing the same phase increment along every bond, starting from $Q=0$. The physical maximum current is $I_{\max}(T)=(2e/\hbar)j_{\max}(T)$. The temperature laws describe $I_{\max}(0)-I_{\max}(T)$, equivalently $j_{\max}(0)-j_{\max}(T)$. The exact signed band minimum is $m(Q)$. Near the gap-closing gradient $Q_c$, its leading approximation is $r=g(Q_c-Q)$, with $g$ the rate at which the gap decreases. The coefficient $\kappa$ multiplies the quadratic momentum dependence of the excitation energy near that minimum.

For physical spacing $a_0$, the continuum quantities obey $Q_{\rm phys}=Q/a_0$, $L_{\rm phys}=La_0$, $\Omega_{\rm phys}=\Omega/a_0$, $g_{\rm phys}=a_0g$, $\kappa_{\rm phys}=a_0^2\kappa$, and $D_{\rm phys}=a_0D$. Thus $g$ and $D$ have units energy times length in the nanowire sections, and $\kappa$ has units energy times length squared. The spacing $a$ used later for the spinful nanowire sets the numerical grid. It is reduced to check convergence and is not the crystal lattice spacing.

\section{Identifying the physical excitations and their gap}
\label{supp:sec:model}
We begin with the real-space model, then find the excitation energies needed to calculate the current. The chain contains $L$ sites, with one effective fermion species at each site. The operator $c_n$ annihilates a fermion at site $n$. For open ends,
\begin{equation}
\begin{aligned}
H={}&-\mu\sum_{n=1}^{L}c_n^\dagger c_n\\
&-\sum_{n=1}^{L-1}\left[t c_n^\dagger c_{n+1}
+\Delta e^{iQ(n+1/2)}c_n^\dagger c_{n+1}^\dagger
+\mathrm{H.c.}\right].
\end{aligned}
\label{supp:eq:realspace}
\end{equation}
The three terms describe filling, motion to a neighboring site, and creation or annihilation of a neighboring pair. The pairing strength $\Delta$ is fixed. Its phase is assigned to the bond center and advances by $Q$ between adjacent bonds. The abbreviation H.c. adds the Hermitian-conjugate terms. The displayed order of the pair-creation operators fixes the pairing sign used in the matrix and end-state spinor below.

Writing $c_n=e^{iQn/2}\tilde c_n$ makes the pair term real: its phase factor cancels the two factors multiplying the creation operators. The hopping instead acquires $e^{iQ/2}$. This unitary change of representation leaves energies and local electron weights unchanged. Dropping the tilde, the transformed Hamiltonian contains $-t e^{iQ/2}c_n^\dagger c_{n+1}-\Delta c_n^\dagger c_{n+1}^\dagger+\mathrm{H.c.}$ on each bond, together with the same chemical-potential term. For bulk thermodynamics we Fourier transform the long chain. Pairing mixes electron and hole amplitudes, so the excitation problem in the two-component basis $(c_k,c^\dagger_{-k})^T$ is
\begin{align}
\mathcal H(k,Q)&=\epsilon_0(k,Q)\tau_0+d_z(k,Q)\tau_z+d_y(k)\tau_y,\\
\epsilon_0&=2t\sin k\sin(Q/2),\notag\\
d_z&=-2t\cos k\cos(Q/2)-\mu,\notag\\
d_y&=2\Delta\sin k.
\end{align}
The matrices $\tau_i$ are Pauli matrices in the electron--hole basis and $\tau_0$ is its identity. The convention is $(\tau_y)_{12}=-i$. The corresponding onsite and nearest-neighbor matrices, in the same electron--hole basis, are
\begin{equation}
\begin{aligned}
H_{nn}=H_{00}&=\begin{pmatrix}-\mu&0\\0&\mu\end{pmatrix},\\
H_{n,n+1}=V&=\begin{pmatrix}-te^{iQ/2}&-\Delta\\ \Delta&te^{-iQ/2}\end{pmatrix},
\end{aligned}
\label{supp:eq:blocks}
\end{equation}
so $H(z)=H_{00}+Vz+V^\dagger z^{-1}$ reproduces $\mathcal H(k,Q)$ at $z=e^{ik}$. Reversing both off-diagonal pairing signs changes only the electron--hole basis convention. Energies and electron weights remain the same, but the two-component wavefunctions must be transformed as well. We use the displayed signs throughout the boundary calculation.

Write $E=\sqrt{d_z^2+d_y^2}$. The eigenvalues are $E_\pm=\epsilon_0\pm E$, with $E_-(k)=-E_+(-k)$. Let $\gamma_k$ annihilate one physical Bogoliubov quasiparticle, an excitation that combines electron and hole amplitudes. Diagonalization of the many-body Hamiltonian gives
\begin{equation}
H=\sum_kE_+(k)\left(\gamma_k^\dagger\gamma_k-\frac12\right)-\frac{L\mu}{2}.
\end{equation}
The electron--hole partner therefore does not add an independent excitation. Counting the branch $E_+$ once over the full Brillouin zone gives the grand potential per site,
\begin{equation}
\Omega(Q,\mu,T)=-\frac\mu2-T\int_{-\pi}^{\pi}\frac{\dd k}{2\pi}
\ln\left[2\cosh\frac{E_+(k,Q)}{2T}\right].
\label{supp:eq:Omega}
\end{equation}
The equivalent full-Nambu expression has an extra factor $1/2$ multiplying the sum over both branches. This counting is standard and is also explicit in the earlier current-carrying-chain treatment~\cite{supp:Medina2024}; it fixes the normalization of the current and stiffness.

Two energies should be distinguished. The signed minimum $m(Q)=\min_kE_+(k,Q)$ tracks the band as it passes through zero. The excitation gap $\min_k|E_+(k,Q)|$ is nonnegative and becomes zero in the gapless regime. A negative $m$ means that part of the quasiparticle band is occupied, not that a physical gap has become negative.

We restrict the generic quadratic analysis to $0<\Delta<t$ and $|\mu|<2\sqrt{t^2-\Delta^2}$. The first finite-momentum threshold for positive $Q$ is
\begin{equation}
Q_c=2\arcsin(\Delta/t),\qquad \cos k_*=-\mu/(2\sqrt{t^2-\Delta^2}).
\end{equation}
The physical $E_+$ branch touches zero at $-k_*$, so its expansion variable is $p=k+k_*$. The endpoints $k_*=0,\pi$ have a different low-energy expansion and are excluded from all generic quadratic formulas below. The usual class-D index diagnoses a gapped topological superconductor. Continuing its algebraic sign into the gapless region does not retain the isolation supplied by the missing bulk gap.

The exact zero-current gap provides a useful reference. Its form changes when the minimum moves from the interior of the momentum interval to an endpoint. For $|\mu|<2t$,
\begin{widetext}
\begin{equation}
m(0)=\begin{cases}
2\Delta\sqrt{1-\mu^2/[4(t^2-\Delta^2)]},
& |\mu|\leq2(t^2-\Delta^2)/t,\\
2t-|\mu|,&2(t^2-\Delta^2)/t<|\mu|<2t.
\end{cases}
\label{supp:eq:gap0}
\end{equation}
\end{widetext}
To derive this, minimize $E^2=4(t^2-\Delta^2)\cos^2 k+4t\mu\cos k+\mu^2+4\Delta^2$ with respect to $\cos k\in[-1,1]$. The first expression applies when the minimum of this quadratic lies inside $[-1,1]$. Otherwise the minimum occurs at an endpoint and gives the second expression.

\section{How thermal excitations change the current}
The states near the closing gap control the unusual temperature dependence. Here ``soft'' means that their excitation energy tends to zero. Near the minimum, the quadratic expansion is
\begin{equation}
\begin{aligned}
E_+(k,Q)&=r+\kappa p^2+O\!\left(p^3,(Q_c-Q)p,(Q_c-Q)^2\right),\\
r&=g(Q_c-Q),\qquad p=k+k_*,\\
g&=\sqrt{t^2-\Delta^2}\sin k_*,\qquad
\kappa=\frac{(t^2-\Delta^2)\sin k_*}{\Delta}.
\end{aligned}
\end{equation}
Here $p$ is only the local momentum coordinate used in the integrals below. The Letter writes the same displacement explicitly as $k+k_*$. The remaining states contribute a smooth zero-temperature background. After separating that part, the low-energy grand potential is
\begin{align}
\Omega_{\mathrm{s}}&=-T\int_{-\infty}^{\infty}\frac{\dd p}{2\pi}
\ln[1+e^{-(r+\kappa p^2)/T}]\\
&=\frac{T^{3/2}}{2\sqrt{\pi\kappa}}\Li_{3/2}(-e^{-r/T}).
\label{supp:eq:polylog}
\end{align}
For $r>0$, expand the logarithm in powers of $e^{-r/T}$ and integrate each Gaussian in momentum. Their sum is the polylogarithm $\Li_{3/2}$. The integral form remains valid for every real $r/T$, including the gapless side, and makes clear that the special function is simply a thermal occupation integral.

The density of soft quasiparticles is $n_{\qp}=\partial_r\Omega_{\mathrm{s}}$, and the leading current and stiffness corrections are
\begin{align}
n_{\qp}&=-\frac{\sqrt T}{2\sqrt{\pi\kappa}}\Li_{1/2}(-e^{-r/T}),\\
j_{\mathrm{s}}&=-g n_{\qp},\\
D_{\mathrm{s}}&=\frac{g^2}{2\sqrt{\pi\kappa T}}\Li_{-1/2}(-e^{-r/T}).
\label{supp:eq:Ds}
\end{align}
The current correction is negative because increasing $Q$ lowers the excitation energy and creates more quasiparticles that oppose the imposed current. Smooth changes of $g$ and $\kappa$ give smaller corrections. The low-temperature limit depends on whether the gap is held at zero or kept positive. All expressions in this paragraph refer to the quadratic low-energy theory, with its thermodynamic limit taken before $T\to0^+$.

At the gap closing, $r=0$, the two leading limits are
\begin{align}
\Omega_{\mathrm{s}}(0,T)&=\frac{\Li_{3/2}(-1)}{2\sqrt{\pi\kappa}}T^{3/2}
\simeq-0.2158439906\,\frac{T^{3/2}}{\sqrt\kappa},\label{supp:eq:criticalOmega}\\
D_{\mathrm{s}}(0,T)&=\frac{g^2\Li_{-1/2}(-1)}{2\sqrt{\pi\kappa T}}
\simeq-0.1072255880\,\frac{g^2}{\sqrt{\kappa T}}.\label{supp:eq:criticalD}
\end{align}
The first argument is the gap estimate $r$, not the phase gradient $Q$. No extra amplitude symbol is needed: the numerical factors are values of the same polylogarithms already appearing in Eq.~\eqref{supp:eq:polylog}. For an independent integral check,
\begin{align}
-\frac{\Li_{3/2}(-1)}{2\sqrt\pi}
&=\int_{-\infty}^{\infty}\frac{\dd x}{2\pi}\ln(1+e^{-x^2}),\\
-\frac{\Li_{-1/2}(-1)}{2\sqrt\pi}
&=\int_{-\infty}^{\infty}\frac{\dd x}{8\pi}\operatorname{sech}^2(x^2/2).
\end{align}
Here $x$ is a dimensionless integration variable, used only in these integrals. These equalities also give the exact prefactors without introducing a separate special function or numerical constant.

At fixed positive $r$, taking $T/r\to0$ instead gives
\begin{equation}
\begin{aligned}
\Omega_{\mathrm{s}}(r,T)&\sim-\frac{T^{3/2}}{2\sqrt{\pi\kappa}}e^{-r/T},\\
D_{\mathrm{s}}(r,T)&\sim-\frac{g^2}{2\sqrt{\pi\kappa T}}e^{-r/T}.
\end{aligned}
\label{supp:eq:gappedLowT}
\end{equation}
Both vanish exponentially. These are limits of the quadratic theory. For a fixed lattice point away from the closing, the exact minimum $m(Q)$ must replace $r$ in the exponential, and the local band derivatives must replace $g$ and $\kappa$; this avoids magnifying a small gap error by $1/T$.

On the gapless side, at fixed $r<0$ near the closing, the same low-energy theory gives
\begin{equation}
\Omega_{\mathrm{s}}(r,0)=-\frac{2(-r)^{3/2}}{3\pi\sqrt\kappa},\qquad
D_{\mathrm{s}}(r,0)=-\frac{g^2}{2\pi\sqrt{\kappa(-r)}}.
\label{supp:eq:gaplessLowT}
\end{equation}
Thus cooling at the closing and cooling at a fixed positive gap probe different limits. At $r=0$, states with energy $\kappa p^2\lesssim T$ occupy a momentum interval of order $\sqrt{T/\kappa}$, so the number of thermal excitations falls as $\sqrt T$. Their occupation changes over an energy interval of order $T$, giving an energy sensitivity proportional to $1/T$. The product yields the $T^{-1/2}$ magnitude. Its sign is negative because the additional quasiparticle current opposes the imposed flow.

When the gap is much larger than temperature, $r/T\gg1$, occupations are exponentially small. Expanding directly in $e^{-r/T}$ gives
\begin{equation}
\Li_{-1/2}(-e^{-r/T})=-e^{-r/T}+\sqrt2\,e^{-2r/T}-\sqrt3\,e^{-3r/T}+\cdots.
\label{supp:eq:series}
\end{equation}
The first term gives the dilute thermal population. Retaining the next term, $\sqrt2\,e^{-2r/T}$, estimates the first correction to that approximation.

For numerical work, differentiating Eq.~\eqref{supp:eq:Omega} before integration gives stable expressions directly in terms of the band energies:
\begin{align}
j&=-\frac12\int\frac{\dd k}{2\pi}\tanh(E_+/2T)\,\partial_QE_+,\\
D&=-\frac12\int\frac{\dd k}{2\pi}\tanh(E_+/2T)\,\partial_Q^2E_+\notag\\
&\quad-\int\frac{\dd k}{2\pi}\frac{\operatorname{sech}^2(E_+/2T)}{4T}\,(\partial_QE_+)^2.
\label{supp:eq:Dexact}
\end{align}
The first stiffness term describes how the levels bend as $Q$ changes. The second describes how their occupations adjust. This separation will also distinguish slow and fast measurements. Analytic derivatives avoid taking small differences between nearly equal free energies.

\section{Finding the current maximum and its temperature law}
\subsection{The background current sets the regime}
The maximum occurs where the current stops rising. We therefore need the slope of the background current, not only the location of the gap closing. On the gapped side at zero temperature, every $E_+$ is positive and the odd Doppler term integrates to zero. This gives
\begin{equation}
\begin{aligned}
j_{\reg}&=-\frac12\int\frac{\dd k}{2\pi}\frac{d_z\,\partial_Q d_z}{E},\\
D_{\reg}&=-\frac12\int\frac{\dd k}{2\pi}
\left[\frac{d_y^2(\partial_Qd_z)^2}{E^3}+\frac{d_z\,\partial_Q^2d_z}{E}\right].
\end{aligned}
\label{supp:eq:Dreg}
\end{equation}
Here $\partial_Qd_z=t\cos k\sin(Q/2)$, $\partial_Q^2d_z=(t/2)\cos k\cos(Q/2)$, and $E=\sqrt{d_z^2+d_y^2}$. The direct separation $2E$ between the two matrix eigenvalues remains nonzero at a generic finite-momentum gap closing. These background integrands are therefore smooth even when the physical excitation gap vanishes.

Define $D_0=D_{\reg}(Q_c,0)$ and $B=-\partial_QD_{\reg}|_{Q_c}$. An analytic expression for the latter is
\begin{equation}
B=\frac12\int\frac{\dd k}{2\pi}
\left[\begin{aligned}
&\frac{3d_y^2(\partial_Qd_z)(\partial_Q^2d_z)}{E^3}\\
&-\frac{3d_y^2d_z(\partial_Qd_z)^3}{E^5}-\frac{d_z\,\partial_Qd_z}{4E}
\end{aligned}\right]_{Q=Q_c}.
\label{supp:eq:B}
\end{equation}
We evaluate this integral directly, avoiding finite differences for $B$.

\begin{table*}[t]
\centering
\caption{Numerical benchmarks, in units $t=1$, $\Delta=0.3$.}
\begin{tabular}{lll}
\toprule
Quantity & $\mu=-0.5$ & $\mu=-\mu_*$\\
\midrule
$\mu_*$ & --- & $1.8677242475$\\
$Q_c$ & $0.6093853080$ & $0.6093853080$\\
$g$ & $0.9205976320$ & $0.1946831627$\\
$\kappa$ & $2.927313900$ & $0.6190530027$\\
$D_0$ & $0.1363680983$ & $<4\times10^{-17}$ in magnitude\\
$B$ & not needed for leading positive law & $0.3543302860$\\
$\Omega_{\mathrm{s}}(0,T)/T^{3/2}$ as $T\to0$ & $-0.1261552459$ & ---\\
$\sqrt T D_{\mathrm{s}}(0,T)$ as $T\to0$ & $-0.05311332571$ & ---\\
\bottomrule
\end{tabular}
\end{table*}

The sign map in the Letter classifies the calculated examples. For each example we increase the spatially uniform phase increment from $Q=0$, scan the complete current curve, and locate its maximum using the full current slope. This check matters because the sign at $Q_c$ describes only the neighborhood of the closing. The numerical scan establishes which maximum applies to the displayed cases.

\subsection{One balance equation connects the nearby regimes}
Near $Q_c$, a slowly varying positive background slope competes with the rapidly growing negative thermal correction. Write $D_{\reg}=D_0+B(Q_c-Q)+O((Q_c-Q)^2)$, with $B>0$. When $r/T\gg1$, the balance at the current maximum is
\begin{equation}
D_0+B(Q_c-Q_{\max})-\frac{g^2}{2\sqrt{\pi\kappa T}}e^{-g(Q_c-Q_{\max})/T}=0.
\end{equation}
From this point to the end of this subsection, $r=g[Q_c-Q_{\max}(T)]$ is evaluated at the current maximum. Multiplying by $g/(BT)$ and rearranging gives an equation solved by the real principal Lambert function $W_0$, defined by $W_0(z)e^{W_0(z)}=z$:
\begin{equation}
\frac rT=W_0\!\left[\frac{g^3}{2B\sqrt{\pi\kappa}\,T^{3/2}}
\exp\!\left(\frac{D_0g}{BT}\right)\right]-\frac{D_0g}{BT}.
\label{supp:eq:uniform}
\end{equation}
This is the exact solution of the approximate balance above; its application requires a maximum near $Q_c$ and exponentially small occupations. It uses the gap ratio explicitly, with no additional symbol for $r/T$. For a large positive $D_0g/(BT)$, numerical evaluation is more stable by solving
\[
\ln\!\left(\frac rT+\frac{D_0g}{BT}\right)+\frac rT
=\ln\frac{g^3}{2B\sqrt{\pi\kappa}\,T^{3/2}},
\qquad \frac rT+\frac{D_0g}{BT}>0,
\]
which avoids computing an excessively large exponential.

Once the displacement is known, the current loss has two parts: the change in background current and the opposing current carried by thermal excitations. At the maximum, $j_{\mathrm{s}}=-g n_{\qp}$ and $g^2n_{\qp}/T\simeq D_{\reg}$, so
\begin{equation}
j_{\reg}(Q_c)-j(Q_{\max},T)
\simeq\frac{D_0}{g}(r+T)+\frac{B}{g^2}\left(\frac{r^2}{2}+Tr\right).
\label{supp:eq:dropqc}
\end{equation}
For $D_0\geq0$ with no earlier maximum, $j_{\max}(0)=j_{\reg}(Q_c)$ and this is the thermal reduction of the maximum. For $D_0<0$, its zero-temperature reference is instead the earlier maximum.

For fixed $D_0>0$, define the scale in temperature-energy units by
\begin{equation}
T_* = \frac{g^4}{4\pi\kappa D_0^2},\qquad
\frac rT\simeq\ln\frac{g^2}{2D_0\sqrt{\pi\kappa T}}
=\frac12\ln\frac{T_*}{T}.
\label{supp:eq:Tpositive}
\end{equation}
Substitution into Eq.~\eqref{supp:eq:dropqc}, retaining the leading positive-background terms, gives
\begin{equation}
j_{\max}(0)-j_{\max}(T)
\simeq\frac{D_0T}{2g}\left[\ln\frac{T_*}{T}+2\right].
\end{equation}
This fixes both the scale and the coefficient of the $T\ln(T_*/T)$ law. The constant $2$ is retained explicitly rather than absorbed into a redefinition of $T_*$. The estimate requires $r/T\gg1$, a maximum close to $Q_c$, and $B(Q_c-Q_{\max})\ll D_0$.

At $D_0=0$, the last condition is replaced by the balance with the term proportional to $B$. The appropriate scale is now
\begin{equation}
T_* = \left(\frac{g^3}{2B\sqrt{\pi\kappa}}\right)^{2/3},\qquad
\frac rT=W_0\!\left[\left(\frac{T_*}{T}\right)^{3/2}\right].
\label{supp:eq:Tmarginal}
\end{equation}
Defining $\delta j=j_{\max}(0)-j_{\max}(T)$, the current reduction remains
\begin{equation}
\delta j\simeq\frac{B}{g^2}\left(\frac{r^2}{2}+Tr\right).
\end{equation}
For $T\ll T_*$, the expansion $W_0(z)=\ln z-\ln\ln z+\cdots$ gives
\begin{align}
\frac rT&=\frac32\ln\frac{T_*}{T}
-\ln\!\left[\frac32\ln\frac{T_*}{T}\right]
+O\!\left(\frac{\ln\ln(T_*/T)}{\ln(T_*/T)}\right),\\
\delta j&\sim\frac{9B}{8g^2}T^2\ln^2\frac{T_*}{T}.
\end{align}
The Lambert expression retains the smaller logarithmic corrections that can matter at accessible temperatures. Each $T_*$ has units of energy and is determined by the coefficients of the corresponding limiting balance. Neither is a critical temperature, and neither alone specifies the full range of validity of the quadratic approximation. The positive-background formula becomes nonuniform when $D_0\to0$; Eq.~\eqref{supp:eq:uniform} supplies the crossover. For the $\Delta=0.3t$ benchmarks studied here, these definitions give $T_*\simeq1.05t$ at $\mu=-0.5t$ and $T_*\simeq0.0382t$ at $\mu=-\mu_*$. The physical temperature scales are these energies divided by $k_B$. The changed current power comes from the flatter background, while the excitation minimum remains quadratic.

At the marginal benchmark, the ratios of lattice results to these leading formulas at $T=10^{-6}t$ are $0.9999254$ for $r/T$ and $0.9996446$ for $\delta j$, with no fitted amplitudes. Corrections arise from higher powers of $e^{-r/T}$, the difference between the exact minimum $m$ and its linear approximation $r$, and higher background derivatives. Each must remain small, especially near $k_*=0$ or $\pi$, where the quadratic momentum expansion changes.

\subsection{Quantitative temperature range}
\label{supp:sec:new_temperature_range}
We checked the current-loss formulas against integration of the full lattice spectrum and direct location of its current maximum. Table~\ref{supp:tab:new_temperature_accuracy} uses $\Delta=0.3t$, $\mu=-0.5t$ for the positive-background case, and the precisely tuned value $\mu=-1.8677242475t$ for the marginal case. The positive-background formula retains the additive constant $2$, and the marginal formula retains the full Lambert function above. These comparisons use no fitted coefficients.

\begin{table}[htbp]
\centering
\caption{Relative error $100(\delta j_{\rm formula}/\delta j_{\rm lattice}-1)$ in the thermal current loss. Positive entries mean that the formula overestimates the loss.}
\vspace{2mm}
\label{supp:tab:new_temperature_accuracy}
\begin{tabular}{@{}ccc@{}}
\toprule
$T/t$ & $D_0>0$ error (\%) & $D_0=0$ error (\%)\\
\midrule
$10^{-6}$ & $0.009$ & $0.036$\\
$10^{-5}$ & $0.032$ & $0.255$\\
$10^{-4}$ & $0.120$ & $1.607$\\
$10^{-3}$ & $0.466$ & $7.785$\\
\bottomrule
\end{tabular}
\end{table}

For these benchmarks, the full current-loss estimates remain within one percent for $T\lesssim3.5\times10^{-3}t$ and $T\lesssim5.4\times10^{-5}t$, respectively. Convergence of the leading logarithms alone is substantially slower: at $T=10^{-4}t$, dropping the constant in the positive-background formula underestimates the lattice loss by about $18\%$, while retaining only $T^2\ln^2(T_*/T)$ overestimates the marginal loss by about $29\%$. Quantitative comparisons should therefore retain the complete formulas. These upper bounds are parameter dependent. A finite sample also requires $\pi^2\kappa/L^2\ll T$, together with weak disorder and equilibrated occupations. Near the marginal point, the condition $|D_0|\ll B(Q_c-Q_{\max})$ requires increasingly precise parameter tuning on cooling.

\subsection{A current maximum with a finite gap}
When the zero-temperature maximum occurs at $Q_0<Q_c$, the expansion must be made there rather than at the later gap closing. Let $m_0=m(Q_0)>0$, and let $k_m$ be the momentum of this minimum. Define its thermal shift $u=Q_0-Q$, background slope $B_0=-\partial_QD_{\reg}(Q_0)>0$, gap sensitivity $g_0=-\partial_Qm(Q_0)>0$, and momentum curvature $\kappa_0=\tfrac12\partial_k^2E_+(k_m,Q_0)>0$. The dilute population and stiffness balance are
\begin{equation}
n_0(T)=\sqrt{\frac{T}{4\pi\kappa_0}}e^{-m_0/T},\qquad
B_0u\simeq\frac{g_0^2}{T}n_0e^{-g_0u/T}.
\end{equation}
The displacement and current loss are
\begin{equation}
u=\frac{T}{g_0}W_0\!\left(\frac{g_0^3n_0}{B_0T^2}\right),\qquad
\delta j\simeq B_0\left(\frac{u^2}{2}+\frac{T}{g_0}u\right).
\label{supp:eq:gapped}
\end{equation}
As $T\to0$ at fixed $m_0$, the argument of $W_0$ tends to zero, $g_0u/T\to0$, and $\delta j\sim g_0n_0$. This gives the exponentially small $\sqrt T e^{-m_0/T}$ law. The exact local gap $m_0$ is needed when $Q_0$ remains a finite distance below $Q_c$.

A useful gapped-maximum benchmark is $t=1$, $\Delta=0.3$, $\mu=-1.89$. Lattice integrals give $D_0=-0.02126738648$, $Q_0=0.56445223672$, and $m_0=0.00686779196$, while $Q_c=0.60938530803$.

\subsection{Connecting to the earlier zero-temperature result}
Reference~\cite{supp:Medina2024} uses hopping $w=t$, pairing $\Delta_0=\Delta$, and a phase variable whose magnitude is $Q/2$ in our convention. Reversing its sign reverses the current direction but does not change the maximum current magnitude. Their zero-temperature integral equals $j_{\reg}$ while the spectrum remains gapped. It already includes a maximum before the Lifshitz closing when the regular stiffness turns negative.

For $\Delta_0/w=0.6$ and $|\mu|/w=1.5$, used in their Fig.~6, differentiation of the current gives
\begin{equation}
\begin{gathered}
D_0=-0.03814t,\quad Q_0=1.17676,\\
Q_c=1.28700,\quad m(Q_0)=0.03552t>0.
\end{gathered}
\end{equation}
In the earlier phase convention, the current maximum is at $0.58838$ and the gap closes at $0.64350$. We checked numerically that the current peaks while the spectrum remains gapped by evaluating the current and stiffness along the full gapped branch. This establishes the shared zero-temperature starting point. The finite-temperature calculation adds the three suppression laws and their crossover, including the marginal law. As above, using the zero of $D_0$ to classify a maximum requires checking the rest of the current branch.

\section{Conditions for localized Majorana end states}
To identify the current range with spatially confined end states, we solve the zero-energy lattice equations using $\psi_n=z^n\phi$, where $z$ controls the change from one site to the next and $\phi$ contains the electron and hole amplitudes. Roots with $|z|<1$ decay from the left end. Using the blocks in Eq.~\eqref{supp:eq:blocks}, define $A=\Delta^2-t^2\sin^2(Q/2)$. This difference between the squared pairing and current-induced energy scales controls spatial decay, and recurs throughout the boundary calculation. The zero-energy condition is
\begin{equation}
z^2\det H(z)=A(z^2-1)^2-\left[t\cos(Q/2)(z^2+1)+\mu z\right]^2.
\end{equation}
For $A>0$ and $|\mu|<2\sqrt{t^2-\Delta^2}$, its decaying pair is
\begin{equation}
\begin{aligned}
z_{1,2}&=\frac{-\mu\pm i\sqrt{4(t^2-\Delta^2)-\mu^2}}{2(t\cos(Q/2)+\sqrt A)}
=\rho e^{\pm ik_*},\\
\rho&=\frac{\sqrt{t^2-\Delta^2}}{t\cos(Q/2)+\sqrt A}.
\end{aligned}
\end{equation}
For the pairing signs in Eq.~\eqref{supp:eq:blocks}, both roots share the normalized two-component vector, or spinor,
\begin{equation}
\phi_L=\frac1{\sqrt2}\begin{pmatrix}1\\(\sqrt A-it\sin(Q/2))/\Delta\end{pmatrix}.
\label{supp:eq:spinor}
\end{equation}
Because the two electron--hole vectors are identical, the two spatial solutions can be subtracted to make the wavefunction vanish at the hard wall, site zero. For a chain extending indefinitely to the right, the normalized state is
\begin{equation}
\psi_n=\frac{2\rho^n\sin(k_*n)}{\mathcal N}\phi_L,\qquad
\mathcal N^2=4\sum_{n\geq1}\rho^{2n}\sin^2(k_*n).
\end{equation}
Its overall phase can be chosen to satisfy the Majorana particle--hole condition; this phase does not affect any weight below. The normalization sum is
\begin{equation}
\mathcal N^2=\frac{2\rho^2}{1-\rho^2}
-2\operatorname{Re}\frac{\rho^2e^{2ik_*}}{1-\rho^2e^{2ik_*}}.
\end{equation}
Thus
\begin{equation}
Z_1=|(\psi_1)_e|^2=\frac{2\rho^2\sin^2k_*}{\mathcal N^2}.
\end{equation}
Here the subscript $e$ selects the electron component. The total electron-plus-hole weight at the same site is $2Z_1$. Thus a probability summed over both components is twice the electron weight measured in an electron spectral function.

The amplitude decay length, not the probability decay length, is
\begin{equation}
\xi_M^{-1}=\frac12\ln\frac{t\cos(Q/2)+\sqrt A}{t\cos(Q/2)-\sqrt A}.
\end{equation}
Since $A=\Delta\sqrt{t^2-\Delta^2}(Q_c-Q)+O((Q_c-Q)^2)$, $\xi_M\simeq\sqrt{\kappa/r}$. For a generic nonzero $\sin k_*$, $\mathcal N^2\simeq\xi_M$ and
\begin{equation}
Z_1\simeq2\sin^2k_*\sqrt{r/\kappa}.
\end{equation}
The result gives a simple picture: the normalization grows with the length occupied by the state, so its weight on any fixed end site shrinks. Near $k_*=0,\pi$, a separate endpoint expansion is required.

The end-site Green function provides an independent way to measure this weight. Its zero-energy pole represents the Majorana state, and the pole coefficient, or residue, is $Z_1$. At real probe energy $\varepsilon$ and small positive energy broadening $\eta$, it obeys
\begin{widetext}
\begin{equation}
G_{\rm end}(\varepsilon+i\eta)=[\varepsilon+i\eta-H_{00}-VG_{\rm end}(\varepsilon+i\eta)V^\dagger]^{-1},\qquad
Z_1=\lim_{\eta\to0^+}[-\eta\operatorname{Im}(G_{\rm end}(i\eta))_{ee}].
\end{equation}
\end{widetext}
Iteratively eliminating deeper sites, the decimation method of Ref.~\cite{supp:Sancho1985}, gives the same weight as direct normalization. We keep $\eta$ below the bulk gap and then extrapolate it to zero. This check concerns integrated electron spectral weight. A conductance peak also depends on contact coupling, temperature, and broadening~\cite{supp:Law2009,supp:Leumer2021}.

\section{Why the continuum decay lengths differ}
\label{supp:sec:continuum}
\subsection{The first-order expansion and its range}
The exact localization length grows without bound as the gap closes, whereas the earlier first-order continuum solution gives a shrinking penetration length. We can locate the origin of this contrast by checking the term omitted in that approximation. Equation~(51) and Appendix E of Ref.~\cite{supp:Medina2024} expand about a particle--hole-invariant momentum, $k=0$ or $\pi$, and discard the terms quadratic in momentum in the normal-electron dispersion. In our phase convention its amplitude penetration length is
\begin{equation}
\begin{aligned}
\lambda_{\rm lin}&=\frac{\sqrt{\Delta^2-t^2\sin^2(Q/2)}}{t\cos(Q/2)-|\mu|/2}
=\frac{2\sqrt A}{M},\\
M&=2t\cos(Q/2)-|\mu|,
\end{aligned}
\label{supp:eq:linearprior}
\end{equation}
Here $A=\Delta^2-t^2\sin^2(Q/2)$ is the same quantity as in the boundary solution. The positive energy $M$ measures the normal-band offset at that momentum; it is often called the mass in the first-order equation. We use $\mu<0$ and expand around $k=0$; the positive-$\mu$ case follows by the corresponding momentum shift. At a generic finite-momentum closing, $M$ stays positive as $A\to0$.

To test this approximation, retain the leading quadratic momentum term in the normal-electron energy:
\begin{equation}
\begin{aligned}
\mathcal H(k,Q)&=2t\sin(Q/2)\,k\tau_0\\
&\quad+(-M+t\cos(Q/2)\,k^2)\tau_z+2\Delta k\tau_y+\cdots .
\end{aligned}
\label{supp:eq:curvedH}
\end{equation}
For a decaying wave, write $k=i\zeta$ with $\operatorname{Re}\zeta>0$. Here $\zeta$ is an inverse length, distinct from the energy broadening $\eta$ used above. The zero-energy equation becomes
\begin{equation}
(M+t\cos(Q/2)\,\zeta^2)^2=4A\zeta^2.
\label{supp:eq:etaroot}
\end{equation}
Dropping $t\cos(Q/2)\,\zeta^2$ gives $\zeta=M/(2\sqrt A)$ and Eq.~\eqref{supp:eq:linearprior}. At that root the ratio of the omitted curvature term to the retained mass is
\begin{equation}
\frac{t\cos(Q/2)\,|\zeta|^2}{M}=\frac{t\cos(Q/2)M}{4A}.
\label{supp:eq:curvaturetest}
\end{equation}
This ratio grows without bound as $Q\to Q_c$ at fixed $M>0$. The neglected term is therefore no longer small. A rapidly decaying state needs a large complex momentum, outside the range of the original small-momentum expansion. The discrepancy is not a choice of phase convention or of amplitude versus probability decay length.

Keeping curvature gives the decaying roots of
\begin{equation}
\begin{gathered}
t\cos(Q/2)\,\zeta^2-2\sqrt A\,\zeta+M=0,\\
\zeta_\pm=\frac{\sqrt A\pm\sqrt{A-t\cos(Q/2)M}}{t\cos(Q/2)}.
\end{gathered}
\end{equation}
When $A<t\cos(Q/2)M$, these have a common real part $\sqrt A/(t\cos(Q/2))$ and opposite imaginary parts. The wavefunction oscillates and its amplitude envelope has
\begin{equation}
\xi_{\rm quad}=\frac{t\cos(Q/2)}{\sqrt A}\longrightarrow\infty.
\end{equation}
The curvature-retaining result now has the same leading divergence as the lattice length. Quantitative use of this expansion about zero still requires roots near zero, so it is controlled near the band endpoint. The exact lattice polynomial supplies the corresponding result throughout the oscillatory regime, with finite real momenta $\pm k_*$.

The first-order theory remains useful for a small-mass topological closing within its momentum range. The present closing lies outside that extrapolation. Keeping curvature also supplies the additional decaying solutions needed to impose the hard wall. Thus the approximation and the boundary condition must be treated together.

\begin{figure*}[t]
\centering
\includegraphics[width=\linewidth]{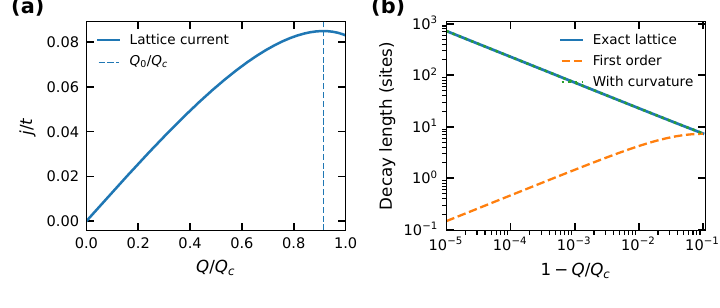}
\caption{We compare the common zero-temperature limit and the two boundary approximations. (a) We calculate the zero-temperature lattice current for $\Delta=0.6t$, $|\mu|=1.5t$, also used in Fig.~6 of Ref.~\cite{supp:Medina2024}. Its maximum precedes $Q_c$ and remains gapped. (b) For $\Delta=0.3t$, $\mu=-1.89t$, we compare the exact lattice decay length with two continuum approximations as the gap closes. The first-order continuum length tends to zero outside its range of validity, whereas retaining normal-band curvature gives the correct divergent limit. We checked numerically that the omitted-term ratio in Eq.~\eqref{supp:eq:curvaturetest} grows near $Q_c$, where the first-order approximation fails.}
\label{supp:fig:comparison}
\end{figure*}

\subsection{A continuum model retaining the required curvature}
The conclusion can also be tested without a lattice. A spinless continuum model with a parabolic normal band and momentum-dependent, $p$-wave pairing retains the required curvature from the start. Using~$\hbar=1$, write
\begin{equation}
\begin{aligned}
\mathcal H(p)&=v_sp\tau_0+\left(\frac{p^2}{2m^*}-\mu'\right)\tau_z+\Delta' p\tau_y,\\
v_s&=\frac{Q}{2m^*},\quad\mu'=\mu-\frac{Q^2}{8m^*}.
\end{aligned}
\end{equation}
Here $m^*$ is the effective mass and $\Delta'$ is the coefficient of momentum-dependent pairing, with units of velocity in this convention. For $v_s<\Delta'$ and $2m^*\mu>m^{*2}\Delta'^2$, the roots in the upper momentum half-plane are
\begin{equation}
p=\pm\sqrt{2m^*\mu-m^{*2}\Delta'^2}
+i m^*\sqrt{\Delta'^2-v_s^2}.
\end{equation}
They share a spinor, so their difference satisfies a hard wall. The decay length is $[m^*\sqrt{\Delta'^2-v_s^2}]^{-1}$. Defining $\Delta_{\rm top}=\Delta'k_F$ and $v_F=k_F/m^*$ using the normal-state Fermi momentum $k_F$, and restoring $\hbar$, gives
\begin{equation}
\xi_{\rm cont}=\frac{\hbar v_F}{\sqrt{\Delta_{\rm top}^2-(\hbar v_FQ/2)^2}}.
\label{supp:eq:continuumxi}
\end{equation}
This length diverges at the continuum gap closing. Both descriptions therefore predict that the localization length grows rather than shrinks. For a quantitative comparison close to a divergence, each model must be measured from its own threshold.

\section{What changes when the wire has finite length}
\label{supp:sec:fss}
A finite wire places the two end states in the same system. As their localization lengths grow, their overlap changes the low-energy spectrum from two nearly isolated end states to standing waves across the wire. The hard walls are at $n=0$ and $n=L+1$, so let $\ell=L+1$ and keep the interference phase $\theta=k_*\ell$ modulo $\pi$. Measure the gap and level energy in units of $\kappa/\ell^2$:
\begin{equation}
\begin{aligned}
x&=\frac{r\ell^2}{\kappa},\qquad
\Phi=\frac{\varepsilon\ell^2}{\kappa},\\
P&=\sqrt{\Phi-x},\qquad \Psi=\sqrt{\Phi+x}.
\end{aligned}
\end{equation}
The quantities $P$ and $\Psi$ describe the oscillating and decaying spatial solutions. At positive energy, roots near $-k_*$ have momentum displacements $\pm P/\ell$, while those near $+k_*$ have displacements $\pm i\Psi/\ell$. When $\Phi<x$, continue the square roots to imaginary values; the final condition remains real.

To first order in a momentum deviation $p_a$, all four spinors at the threshold are proportional to $(1,-i[1+\sqrt{t^2-\Delta^2} p_a/\Delta])^T$. Requiring both spinor components to vanish at both walls gives, after row subtraction and rescaling, the determinant
\begin{widetext}
\begin{equation}
\det\begin{pmatrix}
1&1&1&1\\
P&-P&i\Psi&-i\Psi\\
e^{-i\theta+iP}&e^{-i\theta-iP}&e^{i\theta-\Psi}&e^{i\theta+\Psi}\\
Pe^{-i\theta+iP}&-Pe^{-i\theta-iP}&i\Psi e^{i\theta-\Psi}&-i\Psi e^{i\theta+\Psi}
\end{pmatrix}=0.
\end{equation}
\end{widetext}
When two basis solutions coincide, their common factor does not represent an additional energy level. Removing such factors gives the condition for the physical levels,
\begin{equation}
\cosh\Psi\cos P-\cos(2\theta)
=x\,\frac{\sin P}{P}\frac{\sinh\Psi}{\Psi}.
\label{supp:eq:quant}
\end{equation}
At zero argument, use the continuous limits $\sin P/P=1$ and $\sinh\Psi/\Psi=1$. This equation describes the long-wire, low-energy scaling limit. The finite lattice spectrum supplies an independent test and determines its finite-length corrections.

For $x\gg1$, its lowest level is
\begin{equation}
\Phi\simeq4xe^{-\sqrt x}|\sin\theta|,
\quad\text{or}\quad
\varepsilon_M\simeq4r e^{-\ell/\xi_M}|\sin(k_*\ell)|.
\end{equation}
At the gap closing, $x=0$, the equation becomes $\cosh\sqrt\Phi\cos\sqrt\Phi=\cos2\theta$. For $\theta=\pi/2$, the first positive solution has $\sqrt\Phi=1.8751040687\ldots$, hence $\Phi=3.5160152685\ldots$. The latter is the coefficient multiplying $\kappa/\ell^2$ in the energy. This beam-type critical spectrum has an antecedent in Ref.~\cite{supp:WangSedrakyan2022}. Retaining nonzero $r$ and the interference phase extends the comparison to the approach from localized end states.

\begin{table}[h]
\centering
\caption{Independent ratios of open-chain energies to Eq.~\eqref{supp:eq:quant}, using $\ell=L+1$, $\Delta=0.3t$, $\mu=-0.5t$, and the actual phase $\theta=k_*\ell$.}
\begin{tabular}{rrrr}
\toprule
$x$ & $L=200$ & $L=400$ & $L=800$\\
\midrule
0 & 0.9997549 & 0.9999343 & 0.9999803\\
1 & 0.9998098 & 0.9999488 & 0.9999845\\
4 & 1.0000115 & 1.0000009 & 0.9999986\\
9 & 1.0004777 & 1.0001191 & 1.0000291\\
16 & 1.0013985 & 1.0003509 & 1.0000877\\
\bottomrule
\end{tabular}
\end{table}

For the same parameters and $L=400$, direct diagonalization gives
\begin{equation}
\begin{array}{c|c|c}
Q&\xi_M&\min|E|/t\\\hline
0.605&26.97634&4.99884\times10^{-9}\\
0.609&90.85826&1.53220\times10^{-5}\\
Q_c&\infty&5.65287\times10^{-5}
\end{array}
\end{equation}
The finite energies reflect overlap between the ends, even though a single boundary of an infinitely long wire supports an exact zero mode. Exponentially weak overlap requires $L/\xi_M\gg1$. At $x\lesssim1$, the lowest state extends through the wire. An exponential splitting formula should therefore not be continued all the way to the closing at fixed length.

\section{Relating the end-state length to bulk correlations and current}
\subsection{Two lengths answer different physical questions}
The end-state length describes how far a zero-energy boundary excitation reaches into the wire. An equal-time correlation length describes the occupied bulk states. These need not diverge together. On the gapped side at $T=0$, the matrix projecting onto occupied states is
\begin{equation}
P_-(k)=\frac12\left[1-\frac{d_y\tau_y+d_z\tau_z}{\sqrt{d_z^2+d_y^2}}\right].
\end{equation}
It is independent of the identity term $\epsilon_0$. Thus the complex singularities controlling equal-time correlations follow $d_z^2+d_y^2=0$, or
\begin{equation}
(t\cos(Q/2)\pm\Delta)z^2+\mu z+(t\cos(Q/2)\mp\Delta)=0.
\label{supp:eq:corrpoly}
\end{equation}
These are different roots from those of $\det H(z)=0$. The Green function at zero energy, also called the zero-frequency resolvent, involves the inverse of the full Hamiltonian and uses the latter roots. It therefore shares the diverging length $\xi_M$ with the end state.

In the oscillatory region of Eq.~\eqref{supp:eq:corrpoly}, where $t\cos(Q/2)>\Delta$ and $\mu^2<4(t^2\cos^2(Q/2)-\Delta^2)$, the equal-time correlation length is
\begin{equation}
\xi_{\rm corr}=\frac{2}{\ln[(t\cos(Q/2)+\Delta)/(t\cos(Q/2)-\Delta)]}.
\label{supp:eq:xicorr}
\end{equation}
Outside this region one must use the relevant roots of Eq.~\eqref{supp:eq:corrpoly}, rather than extrapolating Eq.~\eqref{supp:eq:xicorr}. For $\Delta=0.3t$, $\mu=-0.5t$, it stays finite as $Q\to Q_c^-$. These equal-time structures are consistent with the prior correlation-function study~\cite{supp:MedinaCorr2024}. The finite bulk correlation length and diverging end-state length therefore describe different observables. Once the band crosses zero and new states become occupied, the bulk correlations change too.

\subsection{End-state isolation at the largest current}
The transport calculation specifies the phase gradient at which to evaluate the boundary solution. For $D_0>0$ and $D_0=0$, the gap estimate $r(Q_{\max})=g[Q_c-Q_{\max}(T)]$ tends to zero on cooling. Substitution gives
\begin{equation}
\begin{aligned}
\xi_M(Q_{\max},T)&\simeq\sqrt{\frac{\kappa}{g(Q_c-Q_{\max})}},\\
Z_1(Q_{\max},T)&\simeq2\sin^2k_*\sqrt{\frac{g(Q_c-Q_{\max})}{\kappa}},\\
n_{\qp}(Q_{\max},T)&\simeq\frac{T}{g^2}D_{\reg}(Q_{\max},0).
\end{aligned}
\end{equation}
The first two expressions quantify the tradeoff: along the current maximum, the end-state localization length grows and its local spectral weight decreases. The density identity follows from the same activated stiffness balance. When the maximum instead remains gapped at $Q_0$, use the local slope $g_0$ and the exact gap, as in Eq.~\eqref{supp:eq:gapped}.

The same results give a positive criterion for retaining separated end states. Since the walls are separated by $\ell=L+1$, the requirement $\ell/\xi_M\gg1$ becomes
\begin{equation}
g(Q_c-Q)\gg\frac{\kappa}{\ell^2}.
\label{supp:eq:localizedwindow}
\end{equation}
This is a near-closing form of the exact length criterion, not an additional phase boundary. At fixed $Q$ and fixed pairing amplitude, the Hamiltonian and its localization length contain no temperature. Temperature determines the occupations and, when we retune to the current maximum, the selected value of $Q$. For $D_0>0$, separation along that maximum requires
\begin{equation}
\frac{T}{2}\ln\frac{T_*}{T}\gg\frac{\kappa}{\ell^2},
\end{equation}
within the positive-background approximation. For $D_0=0$, the corresponding condition is
\begin{equation}
T W_0\!\left[\left(\frac{T_*}{T}\right)^{3/2}\right]
\gg\frac{\kappa}{\ell^2},
\end{equation}
with the separately defined scale in Eq.~\eqref{supp:eq:Tmarginal}. These inequalities quantify the finite-length restriction on following the maximum toward $Q_c$. A phase gradient held farther below $Q_c$ instead keeps the end-state length finite as temperature is lowered. For $D_0<0$, the maximum already tends to such a finite-gap point, $Q_0$.

Two length requirements have different roles. Majorana isolation requires $\ell\sqrt{r/\kappa}\gg1$. Replacing the thermal spectrum by a continuum requires many momenta within the thermal width, parametrically $\ell\sqrt{T/\kappa}\gg1$, with factors set by the boundary spectrum. Neither follows simply from a long zero-current coherence length. A measured poisoning rate requires a specified coupling to a bath or a tunnel contact; no such rate follows from $n_{\qp}$ alone.

\section{What changes when charge or pairing can adjust}
\subsection{Fixed density and a finite charging penalty}
The Letter first holds chemical potential fixed. To hold electron density fixed instead, the chemical potential must adjust as $Q$ changes. Write $n=-\Omega_\mu$ for the electron density and $F(Q,n)=\Omega+\mu n$ for the corresponding free energy; subscripts denote derivatives. Differentiating at fixed $n$ gives
\begin{equation}
D_n=\Omega_{QQ}-\frac{\Omega_{Q\mu}^2}{\Omega_{\mu\mu}}.
\end{equation}
Positive compressibility means $\Omega_{\mu\mu}<0$, so this adjustment increases the stiffness compared with fixed $\mu$. A finite charging penalty $E_C(n-n_g)^2$ allows an intermediate case: $E_C$ sets the penalty and $n_g$ the preferred density, in the same normalization. Minimizing over $n$ gives
\begin{equation}
D_C=D_n+\frac{\Omega_{Q\mu}^2}{\Omega_{\mu\mu}(1-2E_C\Omega_{\mu\mu})},\qquad
D_\mu\leq D_C\leq D_n.
\end{equation}
The limits are $D_C=D_\mu$ at $E_C=0$ and $D_C\to D_n$ as $E_C\to\infty$.

The key simplification is that $m(Q_c,\mu)=0$ throughout the interval studied here. A small change in $\mu$ therefore does not shift the critical excitation energy to first order: $\partial_\mu r=0$ at the closing. The charge adjustment has no competing $T^{-1/2}$ term and leaves the leading anomaly intact. This statement concerns a thermodynamic path reaching the corresponding critical density and chemical potential. For a model in which $Q_c$ depends on $\mu$, the derivative matrix must be recalculated; the charge constraint can then matter at leading order.

The neutrality of the critical excitation is special to the spinless chain. For one isolated closing minimum, write $\Omega_{ij}=\Omega^{\reg}_{ij}+S m_i m_j$ to leading singular order, where $i,j\in\{Q,\mu\}$, $m_i=\partial_i m$, $S=\partial_m^2\Omega_{\mathrm{s}}<0$, and $\Omega^{\reg}_{\mu\mu}<0$ is finite. The fixed-density derivative then becomes
\begin{equation}
\begin{aligned}
D_n={}&\Omega^{\reg}_{QQ}
-\frac{(\Omega^{\reg}_{Q\mu})^2}{\Omega^{\reg}_{\mu\mu}}\\
&+\frac{S\left(m_Q-\Omega^{\reg}_{Q\mu}m_\mu/\Omega^{\reg}_{\mu\mu}\right)^2}
{1+S m_\mu^2/\Omega^{\reg}_{\mu\mu}}.
\end{aligned}
\label{supp:eq:new_density_projection}
\end{equation}
For $m_\mu\ne0$, the last term remains finite as $S\to-\infty$: fixing electron density cancels the leading $T^{-1/2}$ divergence. The derivative must be evaluated on the chosen density path, whose chemical potential and critical gradient may shift. For the $a=5$ nm, $V_Z=0.40$ meV spinful example of Sec.~\ref{supp:sec:nanowire}, $m_\mu\simeq-0.129656$ at the closing. Its fixed-chemical-potential anomaly therefore cannot be transferred unchanged to fixed density. Several independent closing minima require the full susceptibility matrix; this single-minimum cancellation need not remove every singular contribution.

\subsection{Pairing relaxation must follow a stable state}
\label{supp:sec:amplitude}
Allowing $\Delta$ to adjust asks a different physical question from prescribing it with a rigid parent. The free energy must now include the condensation energy and any restoring force supplied by the parent. Stability is determined by its Hessian, the matrix of second derivatives with respect to $(Q,\Delta)$. Near the band edge this matrix is
\begin{equation}
\begin{aligned}
H&=R+S\bm v\bm v^T,\\
S&=\partial_r^2\Omega_{\mathrm{s}}<0,\\
\bm v&=\left(-g,\frac{2g}{\sqrt{t^2-\Delta^2}}\right)^T,
\end{aligned}
\end{equation}
where $R$ is the smooth background matrix and $\bm v$ gives the sensitivity of the gap to the two variables. The singular part acts along this one direction. At a stationary amplitude minimum, $H_{\Delta\Delta}>0$, allowing the amplitude to adjust gives
\begin{equation}
D_{\rm relaxed}=H_{QQ}-\frac{H_{Q\Delta}^2}{H_{\Delta\Delta}}.
\label{supp:eq:Schur}
\end{equation}
The subtraction has a simple meaning: allowing another stable degree of freedom to adjust makes the phase response softer. While $H_{\Delta\Delta}>0$, the relaxed stiffness cannot exceed $H_{QQ}$. A formally finite result as $S\to-\infty$ does not evade this conclusion, because finite $R_{\Delta\Delta}$ then gives $H_{\Delta\Delta}<0$. The stationary amplitude has already become unstable, so that continuation is not a physical cancellation on a stable branch.

If both coordinates may vary and the background $R$ is positive definite, the first loss of stability occurs when
\begin{equation}
1+S\bm v^TR^{-1}\bm v=0.
\end{equation}
The unstable motion can change phase gradient and amplitude together. Checking the two diagonal entries separately can therefore miss an earlier instability. For a complete device, one must solve the gap equation along the stable branch and include the parent and electromagnetic energy. This identifies precisely what is additional to the fixed-amplitude calculation.

The low-temperature implication is explicit at fixed chemical potential. At $r=0$ in the thermodynamic quadratic theory,
\begin{equation}
H_{\Delta\Delta}
=R_{\Delta\Delta}
-\frac{0.107225588\,v_\Delta^2}{\sqrt{\kappa T}}
+o(T^{-1/2}).
\label{supp:eq:new_amplitude_preemption}
\end{equation}
For finite smooth amplitude rigidity and $v_\Delta\ne0$, a stationary closing cannot remain a local minimum as $T\to0$. The zero-temperature argument follows directly from Eq.~\eqref{supp:eq:gaplessLowT}: an allowed amplitude displacement toward $\delta r<0$ gains energy proportional to $-|\delta r|^{3/2}$, which dominates the regular quadratic restoring cost near a stationary point. Finite size or broadening can cut off this argument. An earlier first-order transition remains possible; a clean one-dimensional weak-coupling example is given in Ref.~\cite{supp:WeiGoldbart2009}. The order and location of the transition in an intrinsic lattice wire require its pairing interaction and comparison of competing free-energy minima. A density constraint must first be included in the amplitude curvature, as above.

\begin{figure*}[t]
\centering
\includegraphics[width=\linewidth]{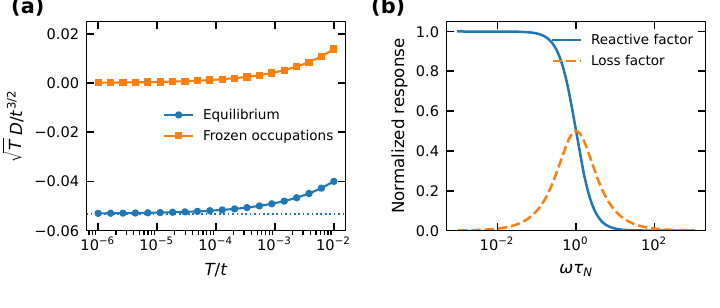}
\caption{We test how the measurement rate selects the observed response. Left: we compare the calculated current slopes when occupations equilibrate or remain fixed, multiplying both by $\sqrt T$ at the gap-closing point. Only the equilibrium result approaches the negative anomaly amplitude. Right: we show the in-phase and out-of-phase factors of the single-relaxation-time model. The horizontal axis is $\omega\tau_N$; conversion to a measured frequency requires the relaxation time.}
\end{figure*}

\section{When a measurement recovers the equilibrium response}
\label{supp:sec:response}
A measurement changes both the energies and, given enough time, their occupations. We separate these effects explicitly. The first term of Eq.~\eqref{supp:eq:Dexact} is the response of the levels with occupations held fixed:
\begin{equation}
D_{\fr}=-\frac12\int\frac{\dd k}{2\pi}\tanh(E_+/2T)\,\partial_Q^2E_+.
\end{equation}
The level curvature already contains the static contribution from virtual transitions between bands. Occupation changes add a separate term. Define the phase-gradient sensitivity $v_k=\partial_QE_+(k,Q)$ and the Fermi function $f(E)=(e^{E/T}+1)^{-1}$. Then
\begin{equation}
\begin{aligned}
D_{\eq}-D_{\fr}&=-\int\frac{\dd k}{2\pi}w_kv_k^2,\\
w_k&=-f'(E_+)=\frac{\operatorname{sech}^2(E_+/2T)}{4T}\geq0.
\end{aligned}
\end{equation}
Near the minimum, every low-energy state has the same leading sensitivity, $v_k\to-g$. This gives the singular contribution $-g^2\int \dd k\,w_k/(2\pi)$. To isolate ordinary redistribution from a change in total number, let $D_N$ be the stiffness when energies equilibrate but quasiparticle number is fixed. Its correction is
\begin{equation}
D_N-D_{\fr}=-\int\frac{\dd k}{2\pi}w_k(v_k-\bar v)^2,\qquad
\bar v=\frac{\int\dd k\,w_kv_k}{\int\dd k\,w_k}.
\label{supp:eq:variance}
\end{equation}
This is the weighted variance of the phase sensitivities. If all thermally occupied states shift by the same amount, redistributing a fixed number changes nothing, and the constant part cancels. Here $\partial_kv_k=0$ at $(-k_*,Q_c)$ as well. The remaining variance is therefore $O(T^{3/2})$, whereas the number-changing contribution $D_{\eq}-D_N$ contains the $T^{-1/2}$ divergence. Numerically, we integrate the centered expression directly rather than subtracting nearly equal moments.

To connect the equilibrium calculation to a measurement, let the occupation relax toward its instantaneous equilibrium value. If $\delta n_k$ is the occupation change and $\delta E_k=v_k\delta Q$ the energy shift, a simple model with number-relaxation time $\tau_N$ is
\begin{equation}
\partial_t\delta n_k=-\frac{\delta n_k-f'(E_+)\delta E_k}{\tau_N},\qquad
\delta E_k=v_k\delta Q.
\end{equation}
With time dependence $e^{-i\omega t}$, it yields the single-time form in the Letter. With a separate energy-redistribution time $\tau_E$, and $D^R_{\rm ad}$ denoting the fixed-occupation causal response, a low-frequency form is
\begin{equation}
\begin{aligned}
D^R(\omega)&=D_{\rm ad}^R(\omega)
+\frac{D_N-D_{\fr}}{1-i\omega\tau_E}\\
&\quad+\frac{D_{\eq}-D_N}{1-i\omega\tau_N},\\
D_{\rm ad}^R(0)&=D_{\fr}.
\end{aligned}
\label{supp:eq:dynamic}
\end{equation}
The two denominators distinguish redistribution at fixed number from a change in number. The static interband contribution is already inside $D_{\fr}$ and must be counted only once. Equation~\eqref{supp:eq:dynamic} takes the relaxation times as inputs; deriving them requires a specified coupling to phonons, the parent, or a contact.

At frequencies below the direct interband threshold, $D_{\rm ad}^R(\omega)-D_{\fr}=O((\hbar\omega)^2)$, controlled by $\hbar\omega\ll2\min_kE(k,Q)$, in the clean gapped direct-band problem. The Doppler shift cancels in the energy of a zero-momentum pair: $E_+(k)+E_+(-k)=2E(k)$. Closing the minimum excitation gap therefore does not by itself lower the threshold for creating a pair with zero total momentum. This explains why low-frequency occupation response and direct optical absorption need not track the same gap.

For the single-time singular term, $D_{\mathrm{s}}<0$ and
\begin{equation}
-\operatorname{Im}D^R_{\mathrm{s}}(\omega)=|D_{\mathrm{s}}|\frac{\omega\tau_N}{1+(\omega\tau_N)^2}.
\end{equation}
This out-of-phase response is largest when one relaxation time matches the inverse angular frequency, $\omega\tau_N=1$. In the conductivity convention $\sigma=(2e/\hbar)^2iD^R/\omega$, the dissipative conductivity is proportional to $|D_{\mathrm{s}}|\tau_N/[1+(\omega\tau_N)^2]$ and is largest at zero frequency, not at $\omega\tau_N=1$. The relaxation pole lies in the lower frequency half plane, as required for causality, and the absorbed-power contribution is nonnegative. The Debye mechanism is established for current-carrying superconductors~\cite{supp:Smith2020}. Here the quadratic minimum fixes its singular weight and shows why changes in quasiparticle number are essential.

\section{Checking the mechanism in a spinful nanowire}
\label{supp:sec:nanowire}
The spinless chain isolates the mechanism and permits exact boundary solutions. We now ask whether the same low-energy response and decay length occur when spin is retained. We use the semiconductor Rashba--Zeeman model of Refs.~\cite{supp:Lutchyn2010,supp:Oreg2010,supp:Stanescu2011} and place it on a numerical lattice of spacing $a$. This keeps large-momentum contributions well defined and allows convergence tests as $a$ is reduced. The normal-state matrix is
\begin{equation}
h(k)=\left[\frac{\hbar^2}{m^*a^2}(1-\cos ka)-\mu\right]\sigma_0
+\frac{\alpha}{a}\sin(ka)\sigma_y+V_Z\sigma_x.
\label{supp:eq:rashbah}
\end{equation}
The matrices $\sigma_i$ act on spin. Here $m^*$ is the effective mass, $\alpha$ the spin--orbit coefficient, and $V_Z$ the Zeeman energy. The induced spin-singlet pairing is $\Delta_{\rm ind}$. In the basis $(c_{k\uparrow},c_{k\downarrow},c^\dagger_{-k\uparrow},c^\dagger_{-k\downarrow})^T$, the full matrix is
\begin{equation}
\mathcal H_{\rm w}(k,Q)=
\begin{pmatrix}
h(k+Q/2)&i\Delta_{\rm ind}\sigma_y\\
-i\Delta_{\rm ind}\sigma_y&-h^T(-k+Q/2)
\end{pmatrix}.
\label{supp:eq:rashba}
\end{equation}
Since $h^T(-k)=h(k)$, its lower diagonal block equals $-h(k-Q/2)$. The transpose and reversed momentum follow from representing a missing electron as a hole. Keeping both ensures the correct relation between the particle and hole sectors. The phase gradient $Q$ and momenta now have physical inverse-length units.

Let $E_b(k,Q)$ and $|u_b(k,Q)\rangle$, $b=1,\ldots,4$, be the eigenvalues and normalized eigenvectors. The grand potential per physical length is
\begin{equation}
\begin{aligned}
\Omega_{\rm w}&=\frac12\int_{-\pi/a}^{\pi/a}\frac{\dd k}{2\pi}\operatorname{tr}h(k+Q/2)\\
&\quad-\frac{T}{2}\int_{-\pi/a}^{\pi/a}\frac{\dd k}{2\pi}
\sum_{b=1}^4\ln\!\left[2\cosh\frac{E_b}{2T}\right].
\end{aligned}
\end{equation}
The first term is independent of $Q$ after integration over a complete Brillouin zone. It is retained to define the thermodynamic normalization; it contributes no phase stiffness. The factor $1/2$ in the second term removes electron--hole double counting.

We need the gap sensitivity and momentum curvature without fitting a narrow minimum. Both follow from the matrix derivatives and its eigenvectors. For a parameter $u$, equal to $Q$ or $k$,
\begin{align}
\partial_u E_b&=\langle u_b|\partial_u\mathcal H_{\rm w}|u_b\rangle,\\
\partial_u^2 E_b&=\langle u_b|\partial_u^2\mathcal H_{\rm w}|u_b\rangle
+2\sum_{c\ne b}\frac{|\langle u_c|\partial_u\mathcal H_{\rm w}|u_b\rangle|^2}{E_b-E_c}.
\label{supp:eq:HFsecond}
\end{align}
This formula assumes a nondegenerate band and applies at the finite-momentum minimum used here. At a band degeneracy the coupled subspace would instead need to be treated together. For example,
\begin{align}
\partial_Q\mathcal H_{\rm w}&=\tfrac12\operatorname{diag}[h'(k+Q/2),h'(k-Q/2)],\\
\partial_Q^2\mathcal H_{\rm w}&=\tfrac14\operatorname{diag}[h''(k+Q/2),-h''(k-Q/2)].
\end{align}
Primes denote momentum derivatives. We locate the critical momentum by solving $E_b=0$ and $\partial_kE_b=0$ together on the positive branch that softens at negative momentum. A separate momentum scan checks that another branch has not closed earlier. The coefficients are $g=-\partial_Q E_b>0$ and $\kappa=\tfrac12\partial_k^2E_b>0$ at that minimum.

The two stiffness contributions are
\begin{align}
D_{\fr}&=-\frac14\int\frac{\dd k}{2\pi}\sum_b
\tanh(E_b/2T)\,\partial_Q^2E_b,\\
D_{\eq}-D_{\fr}&=-\frac{1}{8T}\int\frac{\dd k}{2\pi}\sum_b
\operatorname{sech}^2(E_b/2T)(\partial_QE_b)^2.
\label{supp:eq:rashbastiffness}
\end{align}
The integral resolves the two small momentum regions related by particle--hole symmetry. The factor $1/2$ removes their double counting, so together they give the singular amplitude of one physical branch, as in the spinless model.

We use $\hbar^2/(2m^*)=1465\,\mathrm{meV\,nm^2}$, $\alpha=20\,\mathrm{meV\,nm}$, $\Delta_{\rm ind}=0.25\,\mathrm{meV}$, and $\mu=0$. Two Zeeman energies and two lattice spacings give the results in Table~\ref{supp:tab:rashba}. At $T=0.2\,\mu\mathrm{eV}$, the ratio of the calculated singular stiffness to the quadratic-band prediction is between $1.0009$ and $1.0011$. At $20$ mK it is between $1.0080$ and $1.0086$. The approach toward unity on cooling tests the low-energy approximation. The small deviations are finite-temperature corrections, rather than a difference in particle--hole counting.

\begin{table*}[t]
\centering
\caption{The low-energy mechanism in a spinful nanowire. $D_0$ is the fixed-occupation zero-temperature limit at the closing. The spacings $a=5$ and $10$ nm test lattice-regulator dependence. The common band parameters are given in the text.}
\label{supp:tab:rashba}
\begin{tabular}{rrrrrr}
\toprule
$a$ (nm)&$V_Z$ (meV)&$Q_c$ ($\mu\mathrm m^{-1}$)&$g$ (meV nm)&$\kappa$ (meV nm$^2$)&$D_0$ (meV nm)\\
\midrule
10&1.00&3.3741&35.548&19829&5.6913\\
5 &1.00&3.3797&35.714&19886&5.7199\\
10&0.40&8.0605&21.015&3771.6&3.3204\\
5 &0.40&8.0714&21.039&3770.0&3.3261\\
\bottomrule
\end{tabular}
\end{table*}

The boundary calculation supplies a separate test. We find the spatial factors $z$ that solve the zero-energy lattice equation, independently of the thermodynamic integral. The electron hopping block is
\begin{equation}
V_e=\left[-\frac{\hbar^2}{2m^*a^2}\sigma_0
-\frac{i\alpha}{2a}\sigma_y\right]e^{iQa/2}.
\end{equation}
The full hopping is $V=\operatorname{diag}(V_e,-V_e^*)$. The onsite block $H_0$ contains the normal onsite energy, Zeeman term, and the off-diagonal pairing in Eq.~\eqref{supp:eq:rashba}. We check the matrix identity $H_0+Ve^{ika}+V^\dagger e^{-ika}=\mathcal H_{\rm w}(k,Q)$ before comparing spectra. Multiplication of the zero-energy recurrence by $z$ gives $[Vz^2+H_0z+V^\dagger]\phi=0$. Its eight roots are obtained from the generalized eigenproblem
\begin{equation}
\begin{pmatrix}-H_0&-V^\dagger\\1&0\end{pmatrix}
\begin{pmatrix}z\phi\\\phi\end{pmatrix}
=z\begin{pmatrix}V&0\\0&1\end{pmatrix}
\begin{pmatrix}z\phi\\\phi\end{pmatrix},
\end{equation}
where each entry is a $4\times4$ block. A root inside the unit circle has a decay length $-a/\ln|z|$. The slowest decaying root that actually enters the boundary wavefunction determines $\xi_M$. In the gapped topological regime studied here, the low-energy pair supplies this long tail.

For $a=5$ nm and $V_Z=0.40$ meV, the ratio $\xi_M/\sqrt{\kappa/[g(Q_c-Q)]}$ is $1.0158$, $1.0063$, $1.0031$, and $1.0016$ at $Q/Q_c=0.95$, $0.98$, $0.99$, and $0.995$, respectively. The real part of the root momentum changes weakly with $Q$; unlike the special spinless chain, it is not exactly constant in this multiband model. We checked numerically that reducing the lattice spacing from $10$ to $5$ nm changes the calculated values of $Q_c$, $g$, $\kappa$, and $D_0$ in Table~\ref{supp:tab:rashba} by less than one percent, and that the calculated singular stiffness approaches the quadratic-band result on cooling. The agreement connects the simple band-edge description to this spinful clean-wire model. Determining the current limit of a complete device additionally requires its parent and circuit, rather than only its electronic gap closing.

\section{Matching length, temperature, and measurement time}
\label{supp:sec:window}
\subsection{Length and thermal isolation}
An observable continuum response and spatially isolated end states impose different requirements. To compare them, begin with the finite-size energy scale for a wire of physical length $L_{\rm phys}$:
\begin{equation}
E_L=\frac{\pi^2\kappa}{L_{\rm phys}^2}.
\end{equation}
It is the characteristic finite-size energy of a quadratic band; requiring it to be small compared with temperature ensures that several momentum levels contribute. It is not the exact lowest level of every open chain: that level also depends on the boundary interference phase derived above. Continuum thermodynamics requires $E_L\ll T$ and a dispersion that is approximately quadratic over momenta of order $\sqrt{T/\kappa}$. On the gapped side, spatial isolation requires $L_{\rm phys}/\xi_M\gg1$, and spectral isolation requires the end-mode splitting and linewidth to be small compared with the exact gap $m(Q)>0$.

We combine weak thermal excitation of the bulk with the continuum-response calculation by requiring
\begin{equation}
\begin{aligned}
E_L&\ll T\ll\min[m(Q),E_{\rm quad}],\\
L_{\rm phys}/\xi_M&\gg1,\\
\omega\tau_N&\ll1.
\end{aligned}
\label{supp:eq:combinedwindow}
\end{equation}
Here $E_{\rm quad}$ is the energy interval over which the quadratic spectrum is accurate. The lower bound is a condition for replacing thermally occupied discrete levels by an integral; it is not a lower temperature limit for the existence of an end state. The upper bound $T\ll m(Q)$ keeps bulk occupation small. At fixed $Q$, the spatial condition is independent of temperature in the fixed-amplitude model.

The requirements can be met together. For $m/T\gg1$, the length $\sqrt{\kappa/T}$ needed to resolve thermal momenta exceeds the Majorana length $\xi_M\simeq\sqrt{\kappa/m}$. A wire long enough for continuum thermodynamics can therefore also separate the two end states. A longer wire, however, contains more thermally occupied states. Its mean low-energy population in the activated approximation is
\begin{equation}
\langle N_\qp\rangle\simeq L_{\rm phys}\sqrt{\frac{T}{4\pi\kappa}}e^{-m/T}.
\label{supp:eq:totalpopulation}
\end{equation}
This occupation count quantifies one part of the tradeoff, but not the lifetime of a protected memory. Number equilibration may couple to its encoded degree of freedom. Calculating a poisoning rate requires the environment and transition matrix elements~\cite{supp:Rainis2012}.

The example in the Letter uses the $a=5$ nm, $V_Z=0.40$ meV nanowire of Table~\ref{supp:tab:rashba}. We set $T=20$ mK, so $k_BT=1.7235\,\mu\mathrm{eV}$, and solve for the gradient where the \emph{exact} exterior minimum is $m(Q)=5T$. We obtain
\begin{align}
Q&=7.6624\,\mu\mathrm m^{-1}=0.94932Q_c,\\
m(Q)&=8.6173\,\mu\mathrm{eV},\qquad
\xi_M=0.6725\,\mu\mathrm m.
\end{align}
For $L_{\rm phys}=20\,\mu\mathrm m$, $E_L=0.0930\,\mu\mathrm{eV}$, $T/E_L=18.5$, and $L_{\rm phys}/\xi_M=29.7$. At this fixed phase gradient, $E_L/k_B=1.08$ mK and $m(Q)/k_B=100$ mK. For a practical suppression criterion $m(Q)/T\geq5$, choose temperatures no higher than $20$ mK while staying well above the $1.08$-mK level-spacing scale. The assumptions about relaxation and linewidth must also hold at the chosen temperature; they are tested at the displayed $20$-mK design point rather than predicted over that whole interval. The bulk continuum approximation is thus a leading approximation with a finite-size parameter $\sqrt{\kappa/T}/L_{\rm phys}=0.074$; it is not a subpercent calculation of a particular finite device. Individual boundary corrections should be retained when that accuracy is required. The clean-band stiffness is much more accurately integrated in the infinite system: at $20$ mK its critical singular amplitude differs from the leading quadratic prediction by $0.8\%$. At displacements of two thermal momentum widths from the critical minimum, the band itself differs from the quadratic expression by up to about $7\%$.

The activated population estimate is $\langle N_\qp\rangle\simeq0.026$. The splitting envelope estimated from $4m e^{-L_{\rm phys}/\xi_M}$ is negligible on the microelectronvolt scale; because the prefactor is a scaling estimate and a real device has nonuniform boundaries, no precision prediction of this extremely small energy is implied. The exact bulk calculation at the chosen gradient gives
\begin{equation}
\begin{aligned}
D_\fr&=3.3563\,\mathrm{meV\,nm},\\
D_\eq-D_\fr&=-0.3303\,\mathrm{meV\,nm},\\
D_\eq&=3.0260\,\mathrm{meV\,nm}>0.
\end{aligned}
\end{equation}
The occupation correction is about ten percent of the fixed-occupation stiffness, while the electronic wire stiffness stays positive. Whether that correction is experimentally resolved depends on the parent, contacts, and circuit described below.

\subsection{Parity constraints and rare quasiparticle events}
\label{supp:sec:new_parity_kinetics}
For a finite quadratic wire, let $E_a(Q)>0$ be the bulk excitation energies and let the signed Majorana splitting $\varepsilon_M(Q)$ multiply $n_M-1/2$, with a continuous choice of reference vacuum. The relative total parity is $p=(-1)^{n_M+N_\qp}=\pm1$. Denote the unrestricted partition function by $Z_{\rm u}$ and its free energy by $F_{\rm u}=-T\ln Z_{\rm u}$. Parity projection gives~\cite{supp:Roising2019}
\begin{equation}
\begin{aligned}
Z_p&=\frac{Z_{\rm u}}{2}(1+pA),\\
A&=\tanh\!\frac{\varepsilon_M}{2T}\,A_b,\\
A_b&=\prod_a\tanh\!\frac{E_a}{2T}.
\end{aligned}
\label{supp:eq:new_parity_partition}
\end{equation}
The corresponding free energy and stiffness per physical length are
\begin{equation}
\begin{aligned}
F_p&=F_{\rm u}+T\ln2-T\ln(1+pA),\\
D^{(p)}&=D_{\rm u}-\frac{T}{L_{\rm phys}}\partial_Q^2\ln(1+pA),
\qquad D_{\rm u}=\frac{1}{L_{\rm phys}}\partial_Q^2F_{\rm u}.
\end{aligned}
\label{supp:eq:new_parity_stiffness}
\end{equation}
These expressions hold the pairing amplitude fixed; a charging island additionally requires its charge sectors and electrostatic energies. If $\varepsilon_M(Q)$ vanishes throughout the probe interval, every bulk configuration has one compatible Majorana occupation at the same energy. Its bulk statistics and stiffness therefore equal the unrestricted results. For a small finite splitting, its first two $Q$ derivatives must also be negligible. An isolated interference zero alone does not ensure this equality. The exponential end separation at the illustrative point supports this approximation.

The leading occupation correction has a direct fluctuation form. When the soft levels obey $\partial_QE_a\simeq-g$ and the Majorana derivatives are negligible,
\begin{equation}
D^{(p)}-D_{{\rm fr},p}\simeq
-\frac{g^2}{L_{\rm phys}T}\operatorname{Var}_p(N_\qp).
\label{supp:eq:new_parity_variance}
\end{equation}
Here $D_{{\rm fr},p}$ holds the parity-sector occupations fixed. A participating zero mode retains the unrestricted variance $\sum_a f_a(1-f_a)$, where $f_a=(e^{E_a/T}+1)^{-1}$, even when $\langle N_\qp\rangle\simeq0.026$. If the Majorana occupation is dynamically fixed, bulk parity is separately fixed. In the dilute many-level limit, with $\lambda=\sum_a e^{-E_a/T}\ll1$, the even and odd bulk variances become $2\lambda^2$ and $2\lambda^2/3$, respectively. For only a few thermally relevant levels, the finite-level products must be retained.

Equilibration at fixed total parity can proceed through boundary-assisted terms such as $\gamma_a^\dagger\gamma_M$ or $\gamma_a^\dagger\gamma_M^\dagger$ and their conjugates. These change the bulk number and Majorana occupation together while preserving total parity. Their effect on encoded information depends on the encoding. Bulk pair creation and recombination alone preserve bulk parity. At such small populations, a master equation for the discrete occupations, including boundary transfer, pair processes, injection, and escape, determines the response~\cite{supp:Maisi2013}. The mean population alone supplies no relaxation time. Recovering the equilibrium correction requires detailed balance and relaxation faster than the probe. An excess population well below the thermal population is a useful experimental check on unwanted injection.

For illustration, retain zero or one bulk quasiparticle with a common downward rate $\Gamma_{\rm out}$ and thermally balanced upward rates. Then $\tau_N^{-1}=\Gamma_{\rm out}(1+\lambda)$, while the mean creation rate is approximately $\Gamma_{\rm out}\lambda$. Short excitation lifetimes can therefore coexist with long waiting times between events; measuring the susceptibility requires averaging over them.

A further kinetic restriction follows from the finite-momentum minimum. In a translation-invariant bulk, two quasiparticles near $-k_*$ release energy approximately $2m$ and momentum approximately $-2k_*$ on recombination. For one emitted phonon with linear dispersion and velocity $c_s$, their threshold kinematics require
\begin{equation}
2m\gtrsim2\hbar c_s|k_*|,\qquad
\frac{m}{\hbar|k_*|}\simeq700\,\mathrm{m\,s^{-1}}
\label{supp:eq:new_phonon_kinematics}
\end{equation}
at the illustrative point, using $|k_*|\simeq0.0188\,\mathrm{nm^{-1}}$. Thermal momentum widths, boundaries, disorder, other phonon branches, and exchange with the parent can change this restriction. Their matrix elements determine which process sets the measured number-relaxation time.

\subsection{Disorder scales in the thermal window}
\label{supp:sec:new_disorder_window}
Smooth fluctuations $\delta r(x)$ of the projected gap preserve the homogeneous thermal scaling function when their root-mean-square amplitude satisfies $\sigma_r\ll T$. Short-range disorder requires a specified projection. As a conditional example, take $H_{\rm eff}=r-\kappa\partial_x^2+V_{\rm eff}(x)$ with
\begin{equation}
\overline{V_{\rm eff}(x)V_{\rm eff}(x')}=W\delta(x-x'),
\qquad E_{\rm dis}\sim(W^2/\kappa)^{1/3}.
\label{supp:eq:new_disorder_scale}
\end{equation}
Balancing kinetic energy with potential fluctuations averaged over a wavelength gives this disorder scale. The clean thermal regime requires $T\gg E_{\rm dis}$. For kinetic energy $T\gg E_{\rm dis}$, the Born integral $W\int\dd p\,(T-\kappa p^2+i0)^{-1}/(2\pi)$ gives the spectral half-width, and hence
\begin{equation}
\Gamma_{\rm dis}(T)=\frac{W}{2\sqrt{\kappa T}},\qquad
\frac{\Gamma_{\rm dis}(T)}{T}=\frac{\sqrt{\kappa/T}}{\ell_s(T)},
\label{supp:eq:new_disorder_length}
\end{equation}
where $\ell_s=v_T\tau_s$, $v_T=2\sqrt{\kappa T}/\hbar$, and $\tau_s=\hbar/(2\Gamma_{\rm dis})$. At the displayed $20$-mK point, $\sqrt{\kappa/T}=1.48\,\mu\mathrm m$; requiring $\Gamma_{\rm dis}<0.1T$ gives $\ell_s>14.8\,\mu\mathrm m$ in this model. Retaining clean propagation throughout a $20\,\mu\mathrm m$ wire requires the stronger ballistic condition $\ell_s\gg L_{\rm phys}$. Majorana modes can persist outside this ballistic regime~\cite{supp:Hegde2016}.

Here the scattering rate grows on approaching the edge. Below $E_{\rm dis}$, the Born estimate and clean scaling cease to be controlled. Determining the resulting density of states and end modes requires a calculation with that disorder; replacing temperature by an assumed constant linewidth does not supply it.
These criteria do not yet determine a normal-state mean free path or constitute a disordered-wire calculation. Microscopic disorder must first be projected using the Bogoliubov coherence factors. In particular, the critical spinless mode has $\partial_\mu m=0$, so electrostatic disorder cannot simply be identified with $\delta r=\delta\mu$. Spatial gap variations, scattering, and localized low-energy states must be distinguished when assessing a device.

\subsection{Relaxation, linewidth, and measurement frequency}
The measurement must be slow enough for number relaxation, while the excitations must remain spectrally well defined. A useful sufficient ordering of energy scales is
\begin{equation}
\hbar\omega\ll\frac{\hbar}{\tau_N}\ll T,\qquad
\Gamma\ll \min[T,m(Q)],
\label{supp:eq:timewindow}
\end{equation}
where $\Gamma$ is the spectral linewidth. The first inequality gives occupations time to follow the drive. The second keeps the relaxation energy below the thermal scale. The linewidth bound is a separate requirement: a phenomenological number-relaxation time does not determine every source of spectral broadening. Microscopic energy and recombination times depend on the material and environment~\cite{supp:Kaplan1976,supp:Smith2020}.

As explicit design assumptions, take $\tau_N=10\,\mu\mathrm s$, $\omega/(2\pi)=1$ kHz, and $\Gamma=0.01\,\mu\mathrm{eV}$. Then
\begin{equation}
\begin{aligned}
\omega\tau_N&=0.0628,\\
\hbar\omega&=4.14\times10^{-6}\,\mu\mathrm{eV},\\
\hbar/\tau_N&=6.58\times10^{-5}\,\mu\mathrm{eV}.
\end{aligned}
\end{equation}
All are well below $T$ and $m(Q)$. The reactive occupation factor is $1/[1+(\omega\tau_N)^2]=0.9961$. By contrast, a 5-GHz drive would have $\omega\tau_N\simeq3.1\times10^5$ and would not probe this equilibrium contribution. The model supplies its response weight, but no microscopic prediction or experimental measurement of $\tau_N$ is assumed.

The largest critical signal occurs for $r\lesssim T$, where thermal isolation is weak. At $r=0$, the infinite wire no longer supports an isolated end mode. Choosing $m/T=5$ retains a smaller response while keeping a positive gap several times above temperature. Probing the approach to gap loss and operating a protected memory therefore call for different choices.

\subsection{From the wire response to a circuit signal}
The wire contributes only part of the energy cost of changing the phase. If wire and parent share a uniform gradient, their static stiffnesses add. Electromagnetic energy and any allowed spatial phase redistribution must also be included. Stability requires a positive energy cost for every allowed small variation, including pairing-amplitude changes when they can relax. The parent can stabilize a negative wire contribution, or its own instability can limit the accessible current first.

The illustrative point has total winding $QL_{\rm phys}\simeq153$ radians along the wire. A parent and bias circuit must be able to sustain this distributed gradient; it is not the phase drop of a single short weak link. The wire must also remain sufficiently clean and uniform over $20\,\mu\mathrm m$, and the parent must retain superconductivity at the required field and gradient. These are explicit engineering conditions for the example, rather than claims about a fabricated device. Longer wires improve the thermal-spacing and end-separation conditions while making uniformity more demanding.

For stable externally pinned pairing and a shared uniform gradient, the relevant maximum is determined by the combined current. If the parent response is smooth near the wire closing and its own thermal correction is subleading,
\begin{equation}
D_{\rm tot}=D_{\rm p}+D_{\reg}+D_{\mathrm{s}},\qquad
T_*^{\rm hyb}=\frac{g^4}{4\pi\kappa[D_{\rm p}(Q_c)+D_0]^2}.
\label{supp:eq:new_hybrid_maximum}
\end{equation}
The second expression applies to a nearby stable local maximum with positive combined background; identifying the device maximum still requires the full current curve. The marginal law requires $D_{\rm p}(Q_c)+D_0=0$, rather than $D_0=0$ alone. Hypothetically adding a parent stiffness $10^3$--$10^4$ times $D_0$ to the spinful example gives nominal continuum cancellation temperatures of about $0.63\,\mu$K--$6.3$ nK at the closing, below the $1.08$ mK finite-size scale of the $20\,\mu$m wire. The displayed operating window therefore does not demonstrate such a hybrid maximum.

Parent depairing imposes a separate condition. For an ideal homogeneous diffusive conventional parent at $T=0$~\cite{supp:ClemKogan2012},
\begin{equation}
\Gamma_Q=\frac{\hbar\mathcal D_{\rm p}Q^2}{2},\qquad
\Gamma_{Q,d}\simeq0.237\Delta_{{\rm p},0}.
\label{supp:eq:new_parent_depairing}
\end{equation}
Here $\mathcal D_{\rm p}$ is the parent diffusion constant and $\Delta_{{\rm p},0}$ its zero-current gap, distinct from $\Delta_{\rm ind}$. At $Q=8\,\mu\mathrm m^{-1}$, an assumed $\Delta_{{\rm p},0}=0.25$ meV gives $\mathcal D_{\rm p}\lesssim2.8\times10^{-3}\,\mathrm{m^2/s}$ below this ideal depairing limit; a nearly rigid gap requires the stronger $\Gamma_Q\ll\Delta_{{\rm p},0}$. For weak pair breaking, $\Delta_{\rm p}(Q)\simeq\Delta_{{\rm p},0}-\pi\Gamma_Q/4$. Field and geometry impose additional restrictions; the assumed parent parameters do not identify a verified material or device. For a prescribed smooth $\Delta_{\rm ind}(Q)$, the gap sensitivity becomes $g_{\rm eff}=-\partial_Qm-(\partial_{\Delta_{\rm ind}}m)\Delta'_{\rm ind}(Q)$; the closing, curvature, and background must all be recalculated. Self-consistent pairing additionally requires the stability test of Sec.~\ref{supp:sec:amplitude}.

With $\Omega$ now a grand potential per physical length and phase drop $\phi$, the free energy is $F(\phi)=L_{\rm phys}\Omega(\phi/L_{\rm phys})$. Therefore
\begin{equation}
L_{\rm kin}^{-1}=\left(\frac{2e}{\hbar}\right)^2\frac{D}{L_{\rm phys}}.
\end{equation}
To convert this into a resonator signal, let $\nu_{\rm res}$ be the resonance frequency and $p_L$ the segment's fraction of the total series inductance. For a small inductive change at fixed capacitance,
\begin{equation}
\frac{\delta\nu_{\rm res}}{\nu_{\rm res}}
=\frac{p_L}{2}\frac{\delta L_{\rm segment}^{-1}}{L_{\rm segment}^{-1}},
\end{equation}
The segment inverse inductance is denoted by $L_{\rm segment}^{-1}$. A negative stiffness correction lowers the resonance frequency. A parallel parent dilutes the fractional electronic signal. An absolute frequency shift requires the actual circuit participation and frequency-dependent relaxation, not merely the isolated-wire curvature.

As a useful short-wire comparison, choose $\hbar v_F=72\,\mathrm{meV\,nm}$, $\Delta_{\rm top}=0.070\,\mathrm{meV}$, and $L_{\rm phys}=3\,\mu\mathrm m$. The quadratic coefficient $\kappa=(\hbar v_F)^2/(2\Delta_{\rm top})$ then gives $\kappa/L_{\rm phys}^2=4.11\,\mu\mathrm{eV}$ and $E_L=40.6\,\mu\mathrm{eV}$. These exceed the thermal scale at $20$ mK. A discrete-level thermodynamic calculation, rather than a continuum formula, is needed in that example.

\subsection{Separating the occupation response by frequency}
\label{supp:sec:new_frequency_difference}
A frequency comparison at fixed $Q$ and $T$ can subtract the parent's reactive background if it and the frozen-occupation stiffness are constant across the measurement band. Writing $D'=\operatorname{Re}D^R$, the Debye contribution gives
\begin{equation}
D'_{\rm hyb}(\omega_{\rm lo})-D'_{\rm hyb}(\omega_{\rm hi})
\simeq D_{\mathrm{s}},
\qquad \omega_{\rm lo}\tau_N\ll1\ll\omega_{\rm hi}\tau_N.
\label{supp:eq:new_frequency_difference}
\end{equation}
Both frequencies must remain below other excitation thresholds. The loss quadrature provides another test and peaks at $\omega\tau_N=1$, or $15.9$ kHz for the assumed $\tau_N=10\,\mu\mathrm s$.

Using the exact occupation correction at the displayed nanowire point, its current-response amplitude per imposed phase is $(2e/\hbar)|D_\eq-D_\fr|/L_{\rm phys}=8.04\,\mathrm{pA/rad}$. A small modulation $g\delta Q=0.1T$ corresponds to $\delta\phi=L_{\rm phys}\delta Q\simeq0.164$ rad and an equilibrium signal of about $1.3$ pA. Background subtraction leaves this absolute signal unchanged. Establishing detectability therefore requires the parent's dispersion and losses, phase calibration, and the measurement noise and bandwidth. A gate comparison supplies an additional control when it changes the wire while leaving the parent response approximately fixed.

%

\end{document}